\documentclass[11pt,letterpaper]{article}

\usepackage[margin=1in]{geometry}
\usepackage{amsmath,amssymb,amsthm,mathtools}
\usepackage{enumitem}
\usepackage{microtype}
\usepackage[noend]{algpseudocode}
\usepackage{algorithm}

\usepackage{bm}
\usepackage{color}
\usepackage{comment}
\usepackage[T1]{fontenc}
\usepackage[colorlinks,citecolor=blue,linkcolor=blue,urlcolor=red,pagebackref,hypertexnames=false]{hyperref}
\usepackage{physics}
\usepackage{lineno}

\usepackage{thmtools}
\usepackage{thm-restate}
\theoremstyle{plain}

\newtheorem{theorem}{Theorem}[section]

\newtheorem{lemma}[theorem]{Lemma}
\newtheorem{remark}[theorem]{Remark}
\newtheorem{definition}[theorem]{Definition}
\newtheorem{corollary}[theorem]{Corollary}
\newtheorem{observation}[theorem]{Observation}
\newtheorem{claim}[theorem]{Claim}

\newcommand{\Z}{\mathbb Z}
\newcommand{\R}{\mathbb R}

\newcommand{\x}{\boldsymbol{x}}

\DeclareMathOperator{\polylog}{polylog}

\DeclareMathOperator{\OPT}{OPT}

\newcommand{\eps}{\varepsilon}
\newcommand{\wt}[1]{\widetilde{#1}}
\renewcommand{\vec}{\vb*}

\title{Faster Approximation Schemes for Scheduling on Related Machines}
\author{
  Lin Chen\thanks{chenlin198662@zju.edu.cn. Zhejiang University. }
  \and 
  Tingwei Hu\thanks{tingweihu@zju.edu.cn. Zhejiang University.}
  \and
  Jiayi Lian\thanks{jiayilian@zju.edu.cn. Zhejiang University.}
  \and
  Yuchen Mao\thanks{maoyc@zju.edu.cn. Zhejiang University. }
  \and
  Guochuan Zhang\thanks{zgc@zju.edu.cn. Zhejiang University. }
}

\date{}

\begin{document}
\maketitle

\begin{abstract}
We study the scheduling problem of makespan minimization on a fixed number of related machines. For every fixed number $m$ of machines, we give a randomized fully polynomial-time approximation scheme (FPTAS) that returns a $(1+\eps)$-approximate schedule with high probability in $\widetilde O(n+(1/\eps)^{m-1})$ time, where $n$ is the number of jobs. Compared with the $O(n)+(m/\eps)^{O(m)}$-time FPTAS of Jansen and Mastrolilli (2010), our result achieves an explicit exponent of $m-1$ in $1/\eps$ while retaining a near-linear dependence on $n$. More generally, our framework also yields randomized FPTASs with the same running time for minimizing or maximizing fixed nonnegative, coordinatewise nondecreasing load objectives that are stable under relative perturbations and admit efficient approximate evaluation.

Our approach reduces scheduling to approximating sumsets of vectors representing job assignments. As a key tool, we establish a multidimensional additive combinatorics result showing that, under suitable density and full-dimensionality conditions, a repeated sumset contains a rectangular arithmetic progression that is sufficiently long in each coordinate direction. As a byproduct, we obtain an improved bound for the diagonal Frobenius number in fixed dimension. These additive combinatorics results may be of independent interest.
\end{abstract}

\section{Introduction}
We study the classic scheduling problem of makespan minimization on a fixed number of uniformly related parallel machines, denoted by $Qm\|C_{\max}$. An instance consists of $n$ independent jobs with positive sizes $p_1,\ldots,p_n$ and $m$ machines with positive speeds $s_1,\ldots,s_m$. Processing job $j$ on machine $i$ takes $p_j/s_i$ time. Each job must be assigned to one machine and processed without interruption. A schedule $\sigma$ partitions the jobs into sets $J_1(\sigma),\ldots,J_m(\sigma)$; machine $i$ has load $L_i(\sigma)=\sum_{j\in J_i(\sigma)}p_j/s_i$. The goal is to minimize the makespan $C_{\max}(\sigma)=\max_i L_i(\sigma)$, the time at which all jobs have finished.

Makespan minimization is strongly NP-hard when the number of machines is part of the input, even if all machines have the same speed~\cite{GJ78}. Thus, unless $P=NP$, it admits no fully polynomial-time approximation scheme (FPTAS) in this setting. For fixed $m$, an FPTAS is possible: for any $\eps\in(0,1)$, it returns a feasible schedule of makespan at most $(1+\eps)\OPT$ in time polynomial in the input encoding length and $1/\eps$, where $\OPT$ is the minimum makespan. The main question is how efficiently such a scheme can depend on both the number of jobs and the desired accuracy.

The classical FPTAS of Horowitz and Sahni~\cite{HS76} runs in $O(mn(mn/\eps)^{m-1})$ time and applies even to unrelated machines. Subsequent work reduced the dependence on $n$~\cite{JP01,FJM08}, and Jansen and Mastrolilli~\cite{JM10} obtained an FPTAS with running time $O(n)+(m/\eps)^{O(m)}$. On the lower-bound side, Chen, Jansen, and Zhang~\cite{CJZ18} proved that the Exponential Time Hypothesis~(ETH) excludes an FPTAS with running time $(1/\eps)^{O(m^{1-\delta})}+|I|^{O(1)}$ for every constant $\delta>0$, where $|I|$ is the input encoding length. Very recently, Bringmann, D\"urr, and W\k{e}grzycki~\cite{BDW26} proved a lower bound for makespan minimization on $m$ identical machines with release dates under the Strong Exponential Time Hypothesis~(SETH). For every constant $\delta>0$, they ruled out exact algorithms running in $2^{o(n)}T^{m-1-\delta}$ time, where $T$ is the total processing time, which directly yields an SETH-based lower bound of $(1/\eps)^{m-1-\delta}$ for approximation schemes. Given their result, it seems plausible that $m-1$ may also be the right exponent of $1/\eps$ in approximation schemes for scheduling on identical machines without release dates. In this paper, we attain this candidate exponent for uniformly related machines by giving a randomized FPTAS with running time $\widetilde O(n+(1/\eps)^{m-1})$.

Recent preprints by OpenAI~\cite{OpenAI26ETH} and Claude~\cite{Claude26ETH} claim to have refuted ETH and, consequently, SETH. Our research was inspired by the exponent suggested by the possible lower bounds based on SETH. In light of these developments, however, these conditional lower bounds no longer provide evidence that this exponent is optimal, and further improvements remain an open possibility.

As an extension of our makespan result, the same framework yields randomized FPTASs for a broader class of load objectives with the same running time. Specifically, it supports minimizing or maximizing any fixed nonnegative, coordinatewise nondecreasing objective that is well-behaved: perturbing each machine load by a factor of $1\pm\eps$ preserves the objective value within a factor of $1\pm O(\eps)$. Examples include maximizing the minimum load, minimizing convex power sums, and maximizing concave power sums.

Our algorithms for scheduling are inspired by recent algorithmic advances in Subset Sum. We observe that scheduling problems can be reduced to computing the sum of a collection of vector sets. Assigning job $j$ to machine $i$ contributes the vector $p_j\boldsymbol e_i$, where $\boldsymbol e_i$ is the $i$-th standard basis vector. Thus, the set $\{p_j\boldsymbol e_i:i=1,\ldots,m\}$ represents all possible assignments of job $j$. The sum of these sets over all jobs is exactly the set of attainable work profiles, whose $i$-th coordinate records the total size of jobs assigned to machine $i$. Evaluating these profiles using the machine speeds gives the minimum makespan.
Computing the sum of a collection of sets also plays an important role in algorithms for Subset Sum. Previous work~\cite{GM91,BW21,CLM+24,CLM+26} has used additive combinatorics results on one-dimensional sumsets to reduce the cost of these computations. Applying this approach to scheduling calls for corresponding additive combinatorics results in higher dimensions.

Additive combinatorics studies the size and structure of sets formed by addition. For a finite set $A\subseteq\Z^d$ and a positive integer $k$, the sumset $kA$ consists of all sums of $k$ elements of $A$, with repetitions allowed. Szemer\'edi and Vu~\cite{SV06} developed a broader theory of generalized arithmetic progressions (GAPs) in sumsets of integer sets. Tao and Vu~\cite{TV08} extended this framework to arbitrary abelian groups. To compare with our setting, let $A\subseteq\prod_{i=1}^d\{0,\ldots,N_i\}$ have full affine dimension, and write $n=|A|$ and $\Phi=\prod_{i=1}^d N_i$. Their result (Theorem~1.21) implies that, when $kn\ge C_d\Phi$, the sumset $kA$ contains a proper GAP of rank $d$ and cardinality at least $c_dk^dn$, for constants depending only on $d$. Their result guarantees the existence of a large, full-dimensional GAP, but neither specifies its directions nor provides the individual length bounds required by our scheduling argument.

To obtain the required structure, we establish a multidimensional additive combinatorics result showing that, under a suitable density condition, a repeated sumset contains a rectangular arithmetic progression that is sufficiently long in each coordinate direction.
As a byproduct, we obtain an improved bound for the diagonal Frobenius number in fixed dimension, which may be of independent interest.

\subsection{Our Results}
Our main result is a randomized FPTAS for makespan minimization on a fixed number of uniformly related machines.

\begin{theorem}\label{thm:main}
For every fixed $m\geq1$, there is a randomized FPTAS for $Qm\|C_{\max}$ in $\widetilde O(n+(1/\eps)^{m-1})$ time, with probability at least $1-(n/\eps)^{-O(1)}$.
\end{theorem}

Here $\widetilde O(\cdot)$ suppresses factors polynomial in $\log(n+2)$ and $\log(2/\eps)$, and the hidden constants may depend on $m$. 

Our algorithms also extend to objectives determined by the machine loads. For a fixed function $F:\R_{\geq0}^m\to\R_{\geq0}$, the objective value of a schedule $\sigma$ is $F(L_1(\sigma),\ldots,L_m(\sigma))$, where $L_i(\sigma)$ is the load on machine $i$. We say that $F$ is well-behaved if it can be evaluated to relative accuracy $\eps$ in $\widetilde O(1)$ time and, for all $\boldsymbol x,\boldsymbol y\in\R_{\geq0}^m$ and $\eps\in(0,1)$, $(1-\eps)\boldsymbol x\leq\boldsymbol y\leq(1+\eps)\boldsymbol x$ implies $(1-O(\eps))F(\boldsymbol x)\leq F(\boldsymbol y)\leq(1+O(\eps))F(\boldsymbol x)$ where the constants hidden in $O(\eps)$ depend only on $F$ and $m$. Here, evaluation to relative accuracy $\eps$ means computing an estimate of $F(\boldsymbol x)$ within a multiplicative factor of $1\pm\eps$. 
The proof of the following theorem is given in Appendix~\ref{sec:other-objects}.

\begin{theorem}\label{thm:main-other-object}
For every fixed $m\geq1$ and every fixed coordinatewise nondecreasing well-behaved function $F:\R_{\geq0}^m\to\R_{\geq0}$, there is a randomized FPTAS for minimizing or maximizing $F(L_1(\sigma),\ldots,L_m(\sigma))$ over schedules $\sigma$ on $m$  related machines. Its running time is $\widetilde O(n+(1/\eps)^{m-1})$, and its success probability is at least $1-(n/\eps)^{-O(1)}$.
\end{theorem}

Our scheduling results rely crucially on the following additive-combinatorial theorem, which guarantees the existence of a rectangular arithmetic progression with a separate length bound in each coordinate direction.
In its statement, $[N]=\{0,\ldots,N\}$ and $\mathcal L(A)=\operatorname{span}_{\Z}(A)$ is the lattice generated by $A$. We write $\boldsymbol e_i$ for the $i$th coordinate vector and $\det(Z)$ for the determinant of the lattice $Z$.

\begin{restatable}{theorem}{thmKAcontainsAP}\label{thm:KAcontainsAP-rect}
Let $N_1,\ldots,N_d$ be positive integers, and let $A\subseteq[N_1]\times[N_2]\times\cdots\times[N_d]$ and $0\in A$. Suppose that $Z:=\mathcal L(A)$ is full-dimensional and
\[
    k|A| \geq 12 \cdot 3^d d^{d+2} \prod_{i=1}^d N_i.
\]
Then there exists a vector $\vec{s} \in Z$ such that
\[
    \vec s+\left\{\sum_{i=1}^d z_i\det(Z)\vec e_i:
    z_i\in\mathbb Z,\ |z_i|\le N_i\right\}\subseteq kA.
\]
\end{restatable}

As a byproduct, our additive-combinatorial techniques yield an improved bound on the diagonal Frobenius number in fixed dimension.

Let $A\subseteq\Z^d$ be a finite set, and write $Z=\mathcal L(A)$ for the lattice generated by $A$. Define
\(
\operatorname{Cone}(A)
=\left\{\sum_{\vec a\in A}\lambda_{\vec a}\vec a:\lambda_{\vec a}\ge0\right\}.
\)
The diagonal Frobenius number, introduced by Aliev and Henk~\cite{AH10}, measures how far this cone must be shifted along \(\sum_{\vec a\in A}\vec a\) so that every lattice point in the shifted cone can be represented by a nonnegative integer combination of vectors in \(A\). We denote by $F_{\mathrm{diag}}(A)$ the least $t\in\mathbb Z_{\ge0}$ such that every point of $Z$ in $t\sum_{\vec a\in A}\vec a+\operatorname{Cone}(A)$ is a nonnegative integer combination of vectors in $A$.
Gribanov, Malyshev, and Pardalos~\cite[Theorem~1]{GMP25} proved that $F_{\mathrm{diag}}(A)\le\Delta_Z(A)+O(\log d)$, where $\Delta_Z(A)$ is the maximum absolute determinant of $d$ vectors in $A$ divided by $\det(Z)$. When $d$ is fixed, we improve this bound to $O_d(\Delta_Z(A)/n)$. The full proof is in Appendix~\ref{sec:high-dimensional-frobenius}.

\begin{theorem}\label{cor:diagonal-frobenius}
Let $Z$ be a full-rank lattice and let $A\subseteq Z$ be a finite set with $n=|A|$. Suppose that $|A\bmod\Lambda'|\ge 2$ for every proper sublattice $\Lambda'\subsetneq Z$. Then
\[
    F_{\mathrm{diag}}(A)
    \le 2\cdot3^d\left\lceil\frac{\Delta_Z(A)}{n}\right\rceil+d.
\]
\end{theorem}

Bounds on the diagonal Frobenius number also arise in algorithmic work on parametric integer programming~\cite{BER+25} and block-structured integer programming~\cite{CKL+24}. It would be interesting to investigate whether our sharper bound can be used to improve these algorithms.

\subsection{Technical Overview}
\paragraph{Scheduling Problems}
A work profile records the total job size assigned to each machine; dividing by machine speeds gives the loads and hence the makespan. We approximate these profiles to recover a near-optimal schedule. Since total work is fixed, we keep only $d=m-1$ coordinates and assign the remaining jobs to an implicit machine. Grouping and rounding reduce the problem to instances with $O(1/\eps)$ jobs of integer sizes in $[1/\eps,2/\eps)$. We consider a target box of narrow intervals with lower endpoints $\kappa_i/\eps$, allowing additive error $\widetilde O(\kappa_i)$ in coordinate $i$. Thus, machine $i$ receives $\Theta(\kappa_i)$ jobs.

For a single job, the possible profiles are immediate: its size appears in one coordinate, or all coordinates are zero if it goes to the implicit machine. Profiles of disjoint job groups combine by vector addition, so their profile sets combine by taking a sumset. Following the Subset Sum framework of~\cite{CLM+24}, we merge the sets in a tree. We use sparse convolution while the total output size stays small. Once a level becomes dense, we select sets whose sum contains a grid, with closely spaced values varying independently in every coordinate. This structure allows us to approximate the target box without listing all sums.

A natural approach is to use one leaf per job, since its profiles are easy to list. However, the number of leaves enters the accumulated rounding error, so this approach can exceed the error budget. Random partitions used in \cite{CLM+24} offer a remedy: separating the selected jobs of a fixed target schedule lets each group contribute at most one such job, so a leaf still needs only single-job choices. 
In the scheduling problem, however, different machine targets make this construction more delicate. Separating the jobs for all machines makes the leaf count depend on the largest target scale. Using fewer groups may require larger-target machines to select several jobs from one group, which single-job choices cannot represent. We resolve this conflict by splitting the machines at the first sufficiently large gap between target scales. The smaller scales are comparable up to polylogarithmic factors, so their jobs can be separated with few leaves. For larger scales, concentration bounds control the work within each group, and we compute its assignments recursively after fixing the smaller-scale choice. The reduced job count and fewer machines per call keep the total cost within the required bound.

In the dense case, we need a grid with sufficiently long sides in every machine direction and sufficiently small coordinate spacings, so that we can extend it using the remaining jobs to approximate all work profiles in the target box.
Our additive combinatorics result~(Theorem~\ref{thm:KAcontainsAP-rect}) provides the required directions and side-length bounds, but applies to a repeated sumset $kA$. In one dimension, a multiplicity argument passes from sums of arbitrary sets to this form with only a logarithmic loss in density. In higher dimensions, the extracted set must additionally generate a full-dimensional lattice. This condition need not survive the extraction: frequently occurring vectors may all lie in a proper subspace even when the original sumset is full-dimensional. We address this issue using the structure of scheduling profiles. Keeping the jobs assigned to one explicit machine and moving the others to the implicit machine yields the corresponding axis projection, and we retain these projections throughout the computation. We then let $A$ consist of all vectors appearing in at least $k$ input sets, choosing $k$ so that $kA$ lies inside the original sumset while retaining its density up to a logarithmic factor. Each axis projection appears at least as often as the original vector, so $A$ inherits this projection property. The density bound ensures that no coordinate vanishes identically on $A$; hence $A$ contains a positive multiple of every standard basis vector and generates a full-dimensional lattice.

Finally, we use the jobs left outside the grid construction to extend coverage across the target box. Assigning a job to machine $i$ translates the represented profiles in coordinate $i$. Assigning these jobs one by one produces translates whose spanned coordinate intervals overlap, since the grid's side length in each direction is at least the largest job size. To reach every target upper endpoint, however, the unused jobs must have sufficient total work. In Subset Sum, symmetry guarantees this reserve by restricting targets to at most half the total sum. For scheduling, we obtain the required reserve by choosing the machine with the largest target lower endpoint as the implicit machine and restricting the remaining targets to narrow intervals. Together, these choices leave enough unused work to extend coverage across the entire target box.

\paragraph{Additive Combinatorics Results}
We now outline the main idea to prove the additive combinatorics result we need~(Theorem~\ref{thm:KAcontainsAP-rect}). Our starting point is Kneser's theorem, which controls the growth of sumsets in finite abelian groups. We use the formulation in Tao and Vu~\cite[Theorem~5.5]{TV06}, which applies to finite subsets of any abelian group.

\begin{restatable}[Kneser's theorem~\cite{Kne53}]{theorem}{thmKneser}\label{thm:kneser}
Let $G$ be a finite abelian group, and let
$X,Y\subseteq G$ be nonempty. For any set $S\subseteq G$, define
\(
\operatorname{Sym}_G(S):=\{g\in G:S+g=S\}.
\)
Then
\[
\begin{aligned}
|X+Y|
&\geq |X+\operatorname{Sym}_G(X+Y)|
     +|Y+\operatorname{Sym}_G(X+Y)|
     -|\operatorname{Sym}_G(X+Y)|\\
&\geq |X|+|Y|-|\operatorname{Sym}_G(X+Y)|.
\end{aligned}
\]

\end{restatable}

Iteratively applying Kneser's theorem shows that $kA$ hits every residue for sufficiently large $k$. Erd\H{o}s and Graham used this idea in their study of the Frobenius number~\cite{EG72}, working modulo the largest element. We extend this approach to higher dimensions, where the question is which lattice should play the role of the modulus.

It is natural to consider a lattice $Z$ such that $|A\bmod\Lambda'|\ge 2$ for every proper sublattice $\Lambda'\subsetneq Z$. This implies that $A$ has no nontrivial common divisor in $Z$. Otherwise, we could divide out the common divisor. We may assume that $0\in A$ without loss of generality, since translating $A$ does not affect whether $kA$ covers all residue classes modulo $\Lambda$.

Given any full-rank sublattice $\Lambda\subseteq Z$, we apply Kneser's theorem in $Z\bmod \Lambda$. This yields a bound on $k$ that guarantees that $kA$ hits every residue class modulo $\Lambda$. Since we wish to make $k$ as small as possible, we need to choose $\Lambda$ carefully.
Specifically, we select $d$ vectors $b_1,\ldots,b_d\in A$ that maximize the absolute value of their determinant. These vectors form a \emph{barycentric spanner}~\cite{AK08}. Every vector in $A$ can be expressed as a linear combination of them with coefficients in $[-1,1]$.

Once $kA$ hits every residue, its representatives may still be spread throughout $[0,kN]^d$. The spanner coordinates allow us to move them into a common fundamental parallelepiped by adding copies of the basis vectors. Since $0\in A$, each addition of $A$ allows each residue representative either to shift by a basis vector or to stay in place, so all representatives can reach the common parallelepiped within $O(k)$ additions. We then add further copies of the basis vectors to fill adjacent cells. The resulting region is large enough to contain a multidimensional arithmetic progression of side length $N$.

\subsection{Related Work}

We use $P$, $Q$, and $R$ for identical, uniformly related, and unrelated machines, respectively.
All schedules considered here are non-preemptive.

\paragraph{Uniformly related machines for input $m$.}
$Q\|C_{\max}$ is strongly NP-hard, already for identical machines, and therefore admits no FPTAS unless $P=NP$~\cite{GJ78}.
Nevertheless, Jansen developed an efficient polynomial-time approximation scheme (EPTAS) with running time $2^{O(\varepsilon^{-2}\log^3(1/\varepsilon))}+\operatorname{poly}(n)$~\cite{Jan10}.
More recently, Jansen, Schumacher, and Solis-Oba obtained an EPTAS running in $O(n)+2^{O(\varepsilon^{-1}\log^2(1/\varepsilon))}$, under the standard assumption $m\le n$~\cite{JSS26}.

\paragraph{Unrelated machines.}
For a fixed number of unrelated machines, the problem $R_m\|C_{\max}$ also admits a fully polynomial-time approximation scheme (FPTAS). Horowitz and Sahni developed the first such scheme, with running time $O\!\left(mn(mn/\varepsilon)^{m-1}\right)$~\cite{HS76}.
Jansen and Porkolab improved the running time to $O\!\left(n(m/\varepsilon)^{O(m)}\right)$~\cite{JP01}.
Subsequently, Fishkin, Jansen, and Mastrolilli obtained an FPTAS with running time $O(n)+(\log m/\varepsilon)^{O(m^2)}$~\cite{FJM08}.
Jansen and Mastrolilli further improved this bound to $O(n)+2^{O(m\log(m/\varepsilon))}$, which can be written as $O(n)+(1/\varepsilon)^{O(m)}$ when $\varepsilon<1/m$~\cite{JM10}.

When the number of machines is part of the input, Lenstra, Shmoys, and Tardos gave a polynomial-time $2$-approximation algorithm and proved that no polynomial-time algorithm can achieve an approximation ratio below $3/2$ unless $P=NP$~\cite{LST90}.

\paragraph{With release times and deadlines.}
With both release times $r_j$ and deadlines $d_j$, the problems are $Q_m|r_j,\ C_j\le d_j|C_{\max}$ and $R_m|r_j,\ C_j\le d_j|C_{\max}$: every job must start no earlier than $r_j$ and finish no later than $d_j$.
Feasibility is NP-complete already on a single machine~\cite{LRB77}. A polynomial-time approximation algorithm returning a feasible schedule whenever one exists would decide feasibility by checking its output. Consequently, unless $P=NP$, neither problem admits a polynomial-time approximation algorithm with any constant approximation ratio, even for fixed $m$.

\paragraph{Other load objectives.} 

Several approximation schemes handle objectives determined by machine loads. For identical machines, Alon, Azar, Woeginger, and Yadid gave linear-time PTASs for minimizing $\sum_i f(L_i)$ and $\max_i f(L_i)$ when $f$ is convex, and for maximizing $\sum_i f(L_i)$ and $\min_i f(L_i)$ when $f$ is concave, for fixed nonnegative $f$ satisfying their relative-continuity condition $(F^*)$~\cite{AAW+98}. For these objective families, Jansen, Klein, and Verschae obtained EPTASs running in $2^{\widetilde O(1/\eps)}+O(n\log n)$ when the input tolerance in the relative-continuity condition can be chosen as $\Omega(\eps)$~\cite{JKV20}.
Epstein and Sgall extended such schemes to uniformly related machines~\cite{ES04}. For fixed nonnegative $f$ satisfying $(F^*)$ and admitting polynomial-time approximate evaluation, their PTASs cover both sum objectives when $x\mapsto f(e^x)$ is convex, and both extremal objectives when $f$ is bimodal. On identical machines, their PTASs require no additional convexity, concavity, or bimodality assumption. These results allow the number of machines to be part of the input.
For a fixed number of unrelated machines, the approximate Pareto-set framework of Mittal and Schulz gives FPTASs for coordinatewise nondecreasing load objectives satisfying a fixed polynomial scaling bound~\cite{MS13}.

For the max--min objective $C_{\min}=\min_i L_i$, Efraimidis and Spirakis gave an FPTAS running in $\widetilde{O}(n+(1/\eps)^{O(m)})$ time for a fixed number of unrelated machines, which also applies to uniformly related machines~\cite{ES06}. Epstein and van Stee obtained a PTAS for uniformly related machines whose running time is $O\left(n\log(m/\varepsilon)\right)+m^{O(m^2/\varepsilon^2)}$, linear in $n$ for fixed $m$ and $\varepsilon$~\cite{ES10}.

For every fixed $p>1$, Epstein and Levin obtained an EPTAS for minimizing $\sum_i L_i^p$ on uniformly related machines; the same work gives an EPTAS for maximizing this sum when $0<p<1$ is fixed~\cite{EL14a}. For fixed $p>1$, minimizing the $L_p$ norm has the same approximation complexity after rescaling the accuracy by a constant depending on $p$. The resulting algorithm runs in time $2^{\,2^{(1/\eps)^{O_p(1)}}}|I|^{O(1)}$~\cite{EL14a,Len83}.
For identical machines and every fixed $p>1$, Chen, Tao, and Verschae obtained a PTAS for minimizing $\sum_i L_i^p$ with running time $2^{\widetilde O(\varepsilon^{-1/2})}+n^{O(1)}$, and proved that ETH excludes running time $2^{O((1/\varepsilon)^{1/2-\delta})}+n^{O(1)}$ for every constant $\delta>0$~\cite{CTV26}. When $m=\Omega(\varepsilon^{-1}\log^2(1/\varepsilon))$,  they obtain running time polynomial in $n$ and $1/\varepsilon$. 

\subsection{Paper Organization}
For ease of presentation, we first develop the scheduling FPTAS using our additive-combinatorial result~(Theorem~\ref{thm:KAcontainsAP-rect}), as a black box. We defer its proof to the final technical section.

Section~\ref{sec:Preliminaries} introduces the notation, definitions of set approximation, and convolution algorithms used in the paper. We then reduce makespan minimization to complete-profile problems and subsequently to partial-profile problems on fewer explicit machines in Section~\ref{sec:problem-reduction}. Section~\ref{sec:randomly-partition} presents the random partitioning procedure that constructs the leaf sets and establishes its probability guarantees. In Section~\ref{sec:computing-sumset}, we develop the sumset computation, apply the additive-combinatorial theorem in the dense case, and combine these components to prove the main algorithmic result. The proof of our additive combinatorics result follows in Section~\ref{sec:additive-combinatorics-result}. We conclude in Section~\ref{sec:conclusion}. All omitted proofs appear in the appendices.

\section{Preliminaries}\label{sec:Preliminaries}

\subsection{Notation}
For an integer $N\geq0$, write $[N]=\{0,\ldots,N\}$. Vector inequalities, products, quotients, and rounding operations are interpreted coordinatewise. In particular, $[\boldsymbol a,\boldsymbol b]$ denotes $\prod_i[a_i,b_i]$; half-open boxes are defined in the same way. The sumset of two sets is $A+B=\{\boldsymbol a+\boldsymbol b: \boldsymbol a\in A,\boldsymbol b\in B\}$. The notation $kA$ means a sum of $k$ copies of $A$. We use $\boldsymbol e_i$ for the $i$th standard basis vector and $V\times\{a\}$ for the set obtained by appending coordinate $a$ to all vectors in $V$.

Throughout, the number of machines is fixed, and constants may depend on it. We assume that $1/\eps$ is a power of two; rounding the accuracy down achieves this at the cost of at most a factor of two. All logarithms ($\log$) in this paper are base $2$. The notation $\widetilde O(\cdot)$ suppresses polynomial factors in $\log (|J|+2)$, $\log(2/\eps)$ and $\log(2/q)$, where $q$ is the failure parameter. We use the standard word RAM model of computation throughout the paper.

Jobs are treated as a multiset, so equal sizes retain their multiplicities. We write $\Sigma(J)=\sum_{j\in J}p_j$ and use $\operatorname{supp}(J)$ for the distinct sizes in $J$.

\subsection{Problem Definition}
An instance of $Qm\|C_{\max}$ consists of a multiset $J$ of jobs with positive rational sizes $p_j$ and $m$ machines with positive rational speeds $\boldsymbol s=(s_1,\ldots,s_m)$. Every job may be assigned to any machine. A feasible schedule $\sigma$ of $J$ is a partition of the job occurrences into disjoint sets $J_1(\sigma),\ldots,J_m(\sigma)$, where $J_i(\sigma)$ contains the jobs assigned to machine $i$. Its work profile is $\boldsymbol P(\sigma)=(P_1(\sigma),\ldots,P_m(\sigma))$, where the $i$th coordinate $P_i(\sigma)=\sum_{j\in J_i(\sigma)}p_j$ records the total work assigned to machine $i$. We define the set of all feasible work profiles for $J$ as:
\[
 \mathcal P(J)=\{\boldsymbol P(\sigma):\sigma\text{ is a feasible schedule for }J\}.
\]
For a coordinate box, write $\mathcal P(J,[\boldsymbol a,\boldsymbol b])=\mathcal P(J)\cap[\boldsymbol a,\boldsymbol b]$. The machine loads are $L_i(\sigma)=P_i(\sigma)/s_i$. The goal is to find a feasible schedule minimizing the makespan, that is, the maximum of machine loads $\max_i L_i(\sigma)$.

An FPTAS returns a feasible schedule whose value is at most $1+\eps$ times the minimum, in time polynomial in the input length and $1/\eps$. A randomized FPTAS has this guarantee with probability at least $1-q$ and runs in time polynomial also in $\log(1/q)$.

\subsection{Approximation Definitions}
Our approximation scheme for $Qm\|C_{\max}$ is based on approximating the set $\mathcal P(J)$ of feasible work profiles. We use both additive and multiplicative notions of set approximation, defined below.

Both notions are two-sided: every point of the original set within the target box must be close to a reported point, and every reported point must be close to some point of the original set. In the latter condition, the point of the original set need not lie in the target box.

\begin{definition}
\label{def:additive-approximation}
Let $S,\wt{S}\subseteq\R_{\geq 0}^d$ be finite sets, let $\boldsymbol{v},\boldsymbol{w}\in \R_{\geq 0}^d$, and let $\boldsymbol\delta\in\mathbb R_{\geq0}^d$. We say that $\wt{S}$ approximates $S\cap [\boldsymbol{v},\boldsymbol{w}]$ with an additive error
$\boldsymbol\delta$ if:
\begin{enumerate}[label=\textup{(\roman*)}]
\item
For every $\x\in S\cap [\boldsymbol{v},\boldsymbol{w}]$, there exists $\wt{\x}\in\wt{S}$ such that $\x-\boldsymbol\delta\leq \wt{\x}\leq \x +\boldsymbol\delta$,
\item
For every $\wt{\x}\in\wt{S}$, there exists $\x\in S$ such that 
$\wt\x-\boldsymbol\delta\leq {\x}\leq \wt\x +\boldsymbol\delta$.
\end{enumerate}
\end{definition}

\begin{definition}
\label{def:relative-approximation}
Let $S,\wt{S}\subseteq\R_{\geq 0}^d$ be finite sets, let $\boldsymbol{v},\boldsymbol{w}\in \R_{\geq 0}^d$, and let $\boldsymbol\eta\in (0,1)^d$. We say that $\wt{S}$ approximates $S\cap [\boldsymbol{v},\boldsymbol{w}]$ with
factor $\boldsymbol 1+\boldsymbol\eta$ if:
\begin{enumerate}[label=\textup{(\roman*)}]
\item
For every $\x\in S\cap [\boldsymbol{v},\boldsymbol{w}]$, there exists $\wt{\x}\in\wt{S}$ such that 
$\x/(\boldsymbol 1+\boldsymbol\eta)\leq \wt{\x}\leq (\boldsymbol 1+\boldsymbol\eta)\x$,
\item
For every $\wt{\x}\in\wt{S}$, there exists $\x\in S$ such that
$\wt\x/(\boldsymbol 1+\boldsymbol\eta)\leq {\x}\leq (\boldsymbol 1+\boldsymbol\eta)\wt\x$.
\end{enumerate}
\end{definition}

The same definitions apply to half-open target boxes. When no box is specified, the approximation concerns the whole set.

\subsection{Convolution Algorithms}
Convolution gives the basic tool for merging profile sets. The standard algorithm uses the FFT.

\begin{lemma}\label{lem:fft}
For fixed $d$ and an integer $N\geq0$, given $A,B\subseteq[N]^d$, we can compute $A+B$ in $O_d((N+1)^d\log(N+2))$ time.
\end{lemma}

Bringmann, Fischer and Nakos~\cite{BFN22} give an algorithm that runs in time nearly linear in the output size. Jin and Xu~\cite{JX24} obtain an $O(|A+B|\log|A+B|)$-time Las Vegas algorithm in expectation. The original algorithms are for integer sets. For fixed $d$, the base-$(2N+1)$ encoding reduces sumsets in $[N]^d$ to integer convolution; this reduction and the resulting bounds are stated in Bringmann, Fischer, and Nakos~\cite{BFN25}. For simplicity, we use the deterministic bound below. 

\begin{lemma}\cite{BFN25}\label{lem:sparst-fft}
    For fixed $d$, given nonempty $A,B\subseteq [N]^d$, we can compute $A + B$ in time
    \begin{itemize}
        \item $O_d(|A+B|\cdot\polylog N)$ by a deterministic algorithm, and
        \item $O_d(|A + B| \cdot \log |A + B|)$ by a Las Vegas algorithm.
    \end{itemize}
\end{lemma}

Rounding on a fixed target scale gives the following additive approximation. 
 
\begin{lemma}\label{lem:fft-approx}
For fixed $d$, finite sets $A,B\subseteq\R_{\geq0}^d$, a positive vector $\boldsymbol t$, and $\eps\in(0,1)$, one can compute a set of size $O_d((1/\eps)^d)$ approximating $(A+B)\cap[\boldsymbol0,\boldsymbol t]$ with additive error $\eps\boldsymbol t$ in $O_d(|A|+|B|+(1/\eps)^d\log(2/\eps))$ time.
\end{lemma}
 
\begin{proof}
Discard input points outside $[\boldsymbol0,\boldsymbol t]$. Round coordinate $i$ of each remaining point down to a multiple of $\eps t_i/2$, compute the sum of the resulting sets by Lemma~\ref{lem:fft}, and retain set points in $[\boldsymbol0,\boldsymbol t]$. Each set has $O_d((1/\eps)^d)$ points. Every target sum rounds to a retained point, and the sum of its two rounding errors is less than $\eps t_i$ in coordinate $i$. Conversely, each retained point is the rounded sum of two original input points and is within the same error of their true sum. The filtering and rounding take linear input time, and Lemma~\ref{lem:fft} gives the stated bound. 
\end{proof}

\begin{remark}
Since all sumset algorithms can backtrack in the same running time, any selected output profile can be traced back to an associated schedule within the same running time and error bounds as the set computation. We therefore focus on approximating profile sets and omit further backtracking details.
\end{remark}

\section{Problem Reduction}\label{sec:problem-reduction}
We obtain the makespan approximation scheme by reducing to profile problems whose job sizes differ by less than a factor of two. We then use the fixed total work to reduce these instances to partial-profile problems on fewer explicit machines. Proofs will be provided in Appendix~\ref{appdex:reduce-problem}.


\begin{definition}[The complete-profile problem]
\label{def:complete-problem}
An instance $(J,\boldsymbol t,q)$ of the complete-profile problem consists
of a multiset $J\subseteq[1/\eps,2/\eps)\cap\mathbb Z$ of
$O(1/\eps)$ jobs, $m$ positive targets
$t_i=O(1/\eps^2)$, and a failure parameter $q\in(0,1)$.
An approximate solution is a set $\wt S$ of size
$\widetilde O((1/\eps)^{m-1})$ which, with probability at least $1-q$,
approximates $\mathcal P(J,[\boldsymbol0,\boldsymbol t])$ with additive error
$\widetilde O(\eps\boldsymbol t)$.
\end{definition}

We first group small jobs and remove machines with small targets, allowing a small increase in the largest target. This leaves only $\widetilde O(1/\eps)$ jobs. We then scale their sizes, partition them into classes whose sizes differ by less than a factor of two, and normalize each class to a complete-profile instance. Combining the class outputs in $m-1$ coordinates lets us test a given capacity vector up to the allowed approximation error, yielding the makespan approximation scheme.

\begin{restatable}{lemma}{lemreductiontomakespan}
\label{lem:reduction-to-makespan}
There is an $\widetilde O(n+(1/\eps)^{m-1})$-time randomized FPTAS for $Qm\|C_{\max}$ if any complete-profile problem $(J,\boldsymbol t,q)$ can be approximately solved in $\widetilde O(|J|+(1/\eps)^{m-1})$ time.
\end{restatable}

The total work of every complete profile is fixed; therefore, we can omit one machine and work with partial schedules on the other machines.
A partial schedule $\sigma$ on $d$ machines consists of pairwise disjoint sets $J_1(\sigma),\ldots,J_d(\sigma)\subseteq J$. Its work profile records their total sizes. All jobs outside these sets are left for an implicit machine $d+1$. Write $\mathcal S(J)$ for the set of partial work profiles, and use $\mathcal S(J,[\boldsymbol a,\boldsymbol b))$ for $\mathcal S(J)\cap[\boldsymbol a,\boldsymbol b)$.

The choice of the omitted coordinate matters: We need the total workload for the jobs to be at least a constant multiple of the total target for the retained coordinates.
We therefore partition the target ranges into narrow boxes and, in each box, omit a coordinate with the largest lower endpoint.

\begin{definition}[The partial-profile problem] \label{def:partial-problem}
An instance $(J,\boldsymbol\kappa,q)$ of the partial-profile problem has dimension $d\geq1$, a multiset $J\subseteq[1/\eps,2/\eps)\cap\mathbb Z$ of $O(1/\eps)$ jobs satisfying $\Sigma(J)\geq\frac{d+1}{d}\sum_{i=1}^d\kappa_i/\eps$, and parameters $1\leq\kappa_1\leq\cdots\leq\kappa_d=O(1/\eps)$ and $q\in(0,1)$. An approximate solution is a set $\wt S$ of size $\widetilde O((1/\eps)^d)$ which, with probability at least $1-q$, approximates
\[
 \mathcal S\left(J, \left[\frac{\boldsymbol\kappa}{\eps}, \frac{(2d+1)\boldsymbol\kappa}{2d\eps}\right)\right)
\]
with additive error $\widetilde O(\boldsymbol\kappa)$.
\end{definition}

\begin{restatable}{lemma}{lemreducetopartialprofileproblem}
\label{lem:reduce-to-partial-profile problem}
If the partial-profile problem in dimension $d$ can be approximately solved in $\widetilde O(|J|+(1/\eps)^d)$ time, then the complete-profile problem on $m$ machines can be approximately solved in $\widetilde O(|J|+(1/\eps)^{m-1})$ time.
\end{restatable}

\section{Random Partitioning}\label{sec:randomly-partition}
We use random partitions of the jobs to construct the leaf sets for the sumset computation. 

\subsection{Probability Bounds}

We first introduce some probability bounds used in random partitioning.
We use two probability lemmas used in Bringmann's Subset Sum algorithm~\cite{Bri17}.

\begin{lemma}[\cite{Bri17}]\label{fact:colorcoding}
    Let $X$ be a multiset of integers. Let $k>0$ be an integer. Let $X_1 \cup \cdots \cup X_{k^2}$ be a random partition of $X$. For any $Y\subseteq X$ with $|Y|\leq k$, with probability at least $1/4$, we have that
    \(
        | Y \cap X_i| \leq 1
    \)
    for all $i \in \{1, \ldots, k^2\}$.
\end{lemma}

\begin{lemma}[\cite{Bri17}]\label{lem:first-layer-color-coding}
    Let $X$ be a multiset of integers. Let $k>0$ be an integer, and let $q\in (0,1)$. Let $X_1,\ldots,X_{k}$ be a random partition of $X$. For any $Y\subseteq X$ with $|Y|\leq k$, with probability at least $1-q$, we have that
    \(
        |Y\cap X_j| \leq \max\{1,6\log\frac{k}{q}\}
    \)
    for all $j \in \{1,\ldots, k\}$.
\end{lemma}

For a fixed set $Y$ of at most $k$ elements, we use the bounds in two stages. First partition into $k$ subsets, so that every subset contains $O(1+\log(k/q))$ elements of $Y$ with high probability. Within each subset, repeated color coding separates its elements of $Y$ in at least one repetition with high probability. On the other hand, if $Y$ contains many elements, the next lemma bounds the number of its elements in each subset by a constant multiple of its mean.

\begin{lemma}\label{lem:color-coding-large-subset}
    Let $X$ be a multiset of integers. Let $k>0$ be an integer, and let $q\in (0,1)$. Let $X_1,\ldots,X_{k}$ be a random partition of $X$. For any $Y\subseteq X$ with $|Y|\geq 3k\log(k/q)$, with probability at least $1-q$, we have that
    \(
        |Y\cap X_j| \leq 2|Y|/k
    \)
    for all $j \in \{1,\ldots, k\}$.
\end{lemma}
\begin{proof}
Each $|Y\cap X_j|$ has mean $|Y|/k$.
The Chernoff bound shows that the probability of exceeding twice its mean is at most
$\exp(-|Y|/(3k))\leq q/k$.
A union bound over the $k$ parts proves the claim.
\end{proof}

\subsection{Leaf Construction}

Fix a partial-profile instance $(J,\boldsymbol\kappa,q)$ on $d$ explicit machines. In a schedule from its target box, machine $i$ receives fewer than $\frac{(2d+1)\kappa_{i}}{2d}$ jobs. We use the gaps between these bounds to split the machines into two groups, handling the first by color coding and the second through recursive complete-profile calls. These recursive calls are justified by induction on the number of machines, since each uses fewer machines than the current complete-profile instance. We complete the inductive argument in the next section.

Recall that $\kappa_1\leq\cdots\leq\kappa_d$.
Let $d'$ be the smallest index in $\{1,\ldots,d-1\}$ satisfying
\[
 6\left\lceil\frac{2d+1}{2d}\kappa_{d'}\right\rceil \log\left(\frac{3d}{q} \left\lceil\frac{2d+1}{2d}\kappa_{d'}\right\rceil\right) <\kappa_{d'+1};
\]
if there is no such index, take $d'=d$. Set $K=\lceil\frac{(2d+1)\kappa_{d'}}{2d}\rceil$ and $R=\lceil\log_{4/3}(3K/q)\rceil$. We first partition the jobs into $K$ subsets. Within each subset, a second partition is repeated $R$ times so that the jobs assigned to machines $1,\ldots,d'$ are separated in at least one repetition. Within each second-layer subset, we therefore need only consider choices that assign at most one job in total to machines $1,\ldots,d'$. Other jobs are handled by a complete-profile call on the remaining machines and one implicit machine.

For these calls, let $\boldsymbol u$ denote the remaining explicit targets, where $u_i=(4d+2)\kappa_i/(dK\eps)$ for $i>d'$. For each recursive output, let $\pi$ discard the implicit coordinate, filter the projected points at the explicit targets plus the call's known coordinatewise additive error bounds, and then cap each retained coordinate at its target $u_i$. The notation $J'\setminus\{a\}$ removes one occurrence of a job of size $a$. An empty recursive job set is handled directly. We combine each point returned by $\pi$ with the zero vector or a single job vector in the first $d'$ coordinates.

\begin{algorithm}[t]
\caption{\texttt{Randomly Partition}$(J,\boldsymbol\kappa,q)$} \label{alg:color-coding}
\begin{algorithmic}[1]
\Require An admissible partial-profile instance $(J,\boldsymbol\kappa,q)$
\Ensure An approximate set of partial work profiles
\State Choose $d'$, $K$, $R$, $\boldsymbol u$, and $\pi$ as above.
\State Partition $J$ independently and uniformly into $J_1,\ldots,J_K$.
\State $\gamma\gets6d\log(3dK/q)$
\State $G\gets$ the least power of two at least $\lceil\gamma\rceil^2$
\State $q_0\gets q/(3R(KG+|J|))$
\For{$r=1,\ldots,R$}
    \For{$\ell=1,\ldots,K$}
        \State Partition $J_\ell$ independently and uniformly into $J_{\ell,1}^{(r)},\ldots,J_{\ell,G}^{(r)}$.
        \For{$g=1,\ldots,G$}
            \State $B\gets J_{\ell,g}^{(r)}$
            \If{$d'=d$}
                \State $S_{\ell,g}^{(r)}\gets \{\boldsymbol0\}\cup\{a\boldsymbol e_i: a\in\operatorname{supp}(B),\ 1\leq i\leq d\}$
            \Else
                \State $\widetilde T\gets \Call{CompleteProfile}{B,(\boldsymbol u,\Sigma(B)),q_0}$
                \State $S_0\gets\{\boldsymbol0_{d'}\}\times\pi(\widetilde T)$\\\Comment{discard the implicit coordinate, filter at target plus error, and then cap at target}
                \For{$a\in\operatorname{supp}(B)$}
                    \State $\widetilde T\gets \Call{CompleteProfile}{B\setminus\{a\}, (\boldsymbol u,\Sigma(B)-a),q_0}$
                    \State $S_a\gets\bigcup_{i=1}^{d'} \bigl(\{a\boldsymbol e_i\}\times\pi(\widetilde T)\bigr)$
                \EndFor
                \State $S_{\ell,g}^{(r)}\gets S_0\cup\bigcup_{a\in\operatorname{supp}(B)}S_a$
            \EndIf
            \State $S_{\ell,g}^{(r)} \leftarrow S_{\ell,g}^{(r)} \cup \{\boldsymbol{0}_d\} \cup \{x_j\boldsymbol{e}_j : \boldsymbol{x} \in S_{\ell,g}^{(r)},\, 1 \le j \le d\}$\label{line:closure}
        \EndFor
    \EndFor
    \State For all $\ell$, merge $S_{\ell,1}^{(r)},\ldots,S_{\ell,G}^{(r)}$ by the sumset procedure below simultaneously, obtaining $S_\ell^{(r)}$
\EndFor
\State $S_\ell\gets\bigcup_{r=1}^R S_\ell^{(r)}$ for $\ell=1,\ldots,K$
\State Merge $S_1,\ldots,S_K$ by the sumset procedure below, obtaining $S$.
\State \Return $S$
\end{algorithmic}
\end{algorithm}

The following lemma explains why this construction preserves a fixed schedule. Its probability guarantee will later be made simultaneous for all target profiles. The sumset procedure used in the algorithm is analyzed in the next section; it either carries out the indicated merges or obtains the required approximation directly.

\begin{lemma}\label{lem:random-partition}
Write $S_\ell=\bigcup_{r=1}^R(S_{\ell,1}^{(r)}+\cdots+S_{\ell,G}^{(r)})$ and $S=S_1+\cdots+S_K$ for the corresponding exact set expressions.
For any fixed $\boldsymbol s\in\mathcal S(J,[\boldsymbol\kappa/\eps, (2d+1)\boldsymbol\kappa/(2d\eps)))$, with probability at least $1-q$, $S$ contains a vector $\widetilde{\boldsymbol s}$ that approximates $\boldsymbol s$ with additive error $\widetilde O(\boldsymbol\kappa)$.
\end{lemma}

\begin{proof}
Fix a partial schedule $\sigma$ with profile $\boldsymbol s$, and let $Y_i$ be its jobs on machine $i$. Since each job has size at least $1/\eps$ and less than $2/\eps$, we have $\kappa_i/2<|Y_i|\leq(2d+1)\kappa_i/(2d)$.

For $i\leq d'$, the set $Y_i$ has at most $K$ jobs. Lemma~\ref{lem:first-layer-color-coding}, with failure parameter $q/(3d)$, shows that every first-layer subset contains at most $6\log(3dK/q)$ of them. For $i>d'$, our choice of $d'$ instead gives $|Y_i|>3K\log(3dK/q)$. Applying Lemma~\ref{lem:color-coding-large-subset} bounds their number in each subset by $2|Y_i|/K\leq(2d+1)\kappa_i/(dK)$, with the same failure parameter. A union bound over machines makes all these bounds hold except with probability $q/3$.

Condition on these first-layer subsets. In a subset $J_\ell$, at most $6d'\log(3dK/q)\leq\gamma$ jobs belong to $Y_1\cup\cdots\cup Y_{d'}$. The second partition has enough subsets to separate them with probability at least $1/4$, by Lemma~\ref{fact:colorcoding}. The probability that none of the $R$ independent repetitions succeeds is at most $(3/4)^R\leq q/(3K)$. Another union bound shows that each of the $K$ subsets has a successful repetition except with probability $q/3$. 

In a successful repetition, each subset contains at most one job assigned by $\sigma$ to machines $1,\ldots,d'$. The leaf construction includes exactly the corresponding size and machine choice, or the zero choice if there is no such job. When $d'=d$, this choice is already a point of the direct leaf set. Otherwise remove the chosen job and examine the remaining explicit coordinates. For each $i>d'$, the total work assigned to machine $i$ within the subset is at most
\[
 \sum_{j\in Y_i\cap J_{\ell,g}^{(r)}}p_j \leq\frac2\eps|Y_i\cap J_\ell| \leq\frac{(4d+2)\kappa_i}{dK\eps}=u_i.
\]
All unused jobs fit on the implicit machine, whose target is the total remaining size. The restriction of $\sigma$ is therefore a feasible profile for the recursive call associated with this choice.

It remains to account for those calls and their errors. Each subset requires one zero-choice call and one call per distinct job size, so the number of calls is at most one plus the number of jobs in the subset. Across all repetitions there are at most $R(KG+|J|)$ calls. Their failure budgets $q_0$ make them all succeed except with probability $q/3$. Every required recursive profile has its explicit coordinates in $[\boldsymbol0,\boldsymbol u]$, so its representative passes the expanded-box filter. Capping the retained coordinates at their targets cannot increase their distance from that profile. Adding the $KG$ selected leaf representatives contributes at most $\widetilde O(KG\eps\boldsymbol u) =\widetilde O(\boldsymbol\kappa)$ error to the recursive coordinates; the first $d'$ coordinates remain exact at the leaves.

If we compute the exact sumset $S$, then there must be some $\widetilde{\boldsymbol{s}} \in S$ that approximates $\boldsymbol s$ with additive error $\widetilde O(\boldsymbol\kappa)$.
The total failure probability is at most $q/3+q/3+q/3=q$.
\end{proof}

We also show that the construction gives leaves with short coordinate ranges. These ranges allow the merge procedure to round at a scale that grows with the level of the tree.

\begin{lemma}\label{lem:leaf-sets}
Once the recursive outputs in Algorithm~\ref{alg:color-coding} are available, all its leaf sets $S_{\ell,g}^{(r)}$ can be formed in $\widetilde O(|J|+(1/\eps)^d)$ time. Their total size has the same bound, and each leaf satisfies
\[
 S_{\ell,g}^{(r)}\subseteq[0,2/\eps]^{d'}\times \prod_{i=d'+1}^d \left[0,\frac{4\kappa_i}{\kappa_{d'}\eps}\right].
\]
\end{lemma}

\begin{proof}
Among the first $d'$ coordinates, a leaf vector has at most one nonzero entry, which is the size of a job. These coordinates therefore lie in $[0,2/\eps]$. For each remaining coordinate, the filter retains only points at most the recursive target plus the known additive error bound. Capping these points at the target changes each coordinate by at most that error bound, so the reverse approximation error increases by at most a factor of two. Using $K\geq(2d+1)\kappa_{d'}/(2d)$, every capped coordinate is at most $u_i\leq4\kappa_i/(\kappa_{d'}\eps)$ and hence lies within the stated range. Adding axis projections preserves the ranges.

If $d'=d$, we form the leaves directly by scanning the subsets, at cost $O(R(KG+|J|))$. Otherwise, a recursive output has size $\widetilde O((1/\eps)^{d-d'})$, and there are at most $KG+|J|$ such outputs per repetition. Since $K=O(1/\eps)$, $G=\widetilde O(1)$, and $|J|=O(1/\eps)$, their combined size and the time needed to assemble the leaves are
$ \widetilde O\bigl(R(KG+|J|)(1/\eps)^{d-d'}\bigr) =\widetilde O((1/\eps)^{d-d'+1}) =\widetilde O((1/\eps)^d)$,
as $d'\geq1$.

Since keeping the jobs assigned to a single explicit machine $j$ and moving the jobs on all other explicit machines to the implicit machine yields a valid partial profile in $\mathcal{S}(J_{\ell,g}^{(r)})$, Line~\ref{line:closure} preserves the additive error bound $\widetilde{O}(\boldsymbol{\kappa}/\kappa_{d'})$ while increasing $|S_{\ell,g}^{(r)}|$ by at most a factor of $d + 1 = O(1)$.
\end{proof}

\section{Approximating the Sumset}\label{sec:computing-sumset}
We now turn to computing the sumset of the leaf sets. The key idea is to combine these sets level by level. If the total size of the computed sets at some level is sufficiently large, we show that they yield a ``dense certificate''. In this case, it suffices to compute the sumset of the sets in the certificate and then extend the resulting set to approximate the entire target box.

\subsection{Dense Certificates}
A dense certificate records a grid represented approximately by partial profiles using only a small fraction of the total work. The remaining jobs allow us to extend its coverage across the target box.

\begin{definition}
Let $A,B\subseteq \mathbb{R}_{\geq 0}^d$ and $\boldsymbol{\delta}\in\mathbb{R}_{\geq 0}^d$. We define $A\subseteq_{\boldsymbol{\delta}} B$ if for every $\boldsymbol{a}\in A$, 
there exists $\boldsymbol{b}\in B$
such that $\boldsymbol{a}-\boldsymbol{\delta}\leq \boldsymbol{b}\leq \boldsymbol{a}+\boldsymbol{\delta}$.
\end{definition}
\begin{definition}
A $\boldsymbol{\kappa}$-grid is a set 
\[
G :=
\boldsymbol{s}+
\left\{
\sum_{j=1}^d z_j\delta_j\boldsymbol{e}_j :
0\leq z_j\leq N_j,\ z_j\in\mathbb{Z}
\right\},
\]
where $0<\delta_j<\kappa_j$, $s_j\geq 0$, $s_j+N_j\delta_j\leq \frac{\kappa_j}{\eps}$ and $N_j\delta_j\geq 2/\eps-1$ for every $j\in[1,d]$.

For $J'\subseteq J$, a dense certificate for $J'$ is a pair $(J'',{S})$ such that
$J''\subseteq J'$, $\Sigma(J'') \leq \frac{1}{2d+2}\Sigma(J')$, and there exists a $\boldsymbol{\kappa}$-grid $G$ such that $G\subseteq_{\widetilde{O}(\boldsymbol{\kappa})} S\subseteq_{\widetilde{O}(\boldsymbol{\kappa})} \mathcal{S}(J'')$.
\end{definition}

The set $S$ may initially be represented as a sum of stored sets; we will form an explicit approximation before using the certificate. The spacing controls the approximation error, the upper corner lies below the target lower endpoints, and each side is long enough to overlap a translate by one job. 
The bound on $\Sigma(J'')$ ensures that most of the jobs remain outside the grid construction. As the following lemma shows, we can use these remaining jobs to extend the grid and approximate the entire target box.

\begin{lemma}\label{lem:extend-dense-certificate}
Let $J$ be a multiset of integers in $[1/\eps,2/\eps)$ with $\Sigma(J)\geq\frac{d+1}{d}\sum_{j=1}^d\kappa_j/\eps$. Given a dense certificate $(J',S')$ for $J$ with $|S'|=\widetilde O((1/\eps)^d)$, one can compute, in $\widetilde O(|J|+(1/\eps)^d)$ time, a set of size $\widetilde O((1/\eps)^d)$ approximating $\mathcal S(J,[\frac{\boldsymbol \kappa}{\eps},\frac{(2d+1)\boldsymbol \kappa}{2d\eps}))$ with additive error $\widetilde O(\boldsymbol\kappa)$.
\end{lemma}

\begin{proof}
Put $U_j=\frac{(2d+1) \kappa_j}{2d\eps}$ and let $p_{\max}$ be the largest job size. The certificate uses at most a $1/(2d+2)$ fraction of the total size, so the jobs outside $J'$ have total size at least $\sum_j U_j$. From these jobs, choose disjoint groups $J_1,\ldots,J_d$ as follows. For machine $j$, take unused jobs until their total first reaches $U_j-p_{\max}$. Each group then has total size at least $U_j-p_{\max}$ and less than $U_j$. The total-size bound ensures that there are enough unused jobs at every step. Fix an ordering
$p_{j,1},\ldots,p_{j,|J_j|}$ of the jobs in each $J_j$.
Define
\[
\boldsymbol{P}:=
\left\{
\sum_{j=1}^d
\left(\sum_{i=1}^{z_j}p_{j,i}\right)\boldsymbol e_j
:
z_j\in\{0,\ldots,|J_j|\}
\text{ for every }j\in[1,d]
\right\}, \qquad S:=
S'+\boldsymbol{P},
\]
where $\sum_{i=1}^{0}p_{j,i}:=0$.
Choosing a point of $\boldsymbol{P}$ amounts to assigning one prefix from $J_j$ to machine $j$. These assignments use no jobs of $J'$. Consequently, every point of $S'+\boldsymbol{P}$ approximates an actual partial profile for $J$.

Let $G$ be a grid witnessing the certificate, with base $\boldsymbol s$ and side lengths $N_j\delta_j$. Consider the intervals obtained by translating $[s_j,s_j+N_j\delta_j]$ by the prefix sums of $J_j$ in coordinate $j$. Consecutive prefixes differ by at most $p_{\max}\leq2/\eps-1\leq N_j\delta_j$, so these intervals overlap. Their union is the interval from $s_j$ to $s_j+N_j\delta_j+\Sigma(J_j)$. Its left endpoint is at most $\kappa_j/\eps$, and its right endpoint is at least $U_j$.

Thus every point of the target box lies in the box spanned by some translate $G+\boldsymbol p$, with $\boldsymbol p\in \boldsymbol P$. Within this translate, rounding a coordinate to the next grid point changes it by less than $\delta_j<\kappa_j$. The resulting grid point approximates the target point with additive error $O(\boldsymbol{\kappa})$. This proves coverage of the target box by $S'+\boldsymbol{P}$. 

It remains to approximate this sum. Discard points of $S'$ outside $[\boldsymbol0,\boldsymbol\kappa/\eps]$ expanded by the additive error $\widetilde O(\boldsymbol\kappa)$. Now round both summands down with coordinate spacings $\boldsymbol\kappa$ and compute
\[
 \widetilde S=\boldsymbol\kappa\left( \{\lfloor\boldsymbol x/\boldsymbol\kappa\rfloor:\boldsymbol x\in S'\} +\{\lfloor\boldsymbol x/\boldsymbol\kappa\rfloor:\boldsymbol x\in\boldsymbol{P}\}\right).
\]
The additional error is less than $2\kappa_j$ in coordinate $j$. Each rounded coordinate has $\widetilde O(1/\eps)$ possible values. Building the prefixes takes $O(|J|)$ time, and the rounded sumset can be computed in $\widetilde O((1/\eps)^d)$ time, with the same bound on its size.
\end{proof}

To obtain a dense certificate, we apply Theorem~\ref{thm:KAcontainsAP-rect} to a repeated sumset contained in the sum of the computed sets. Its generating set must span a full-dimensional lattice. We ensure this using a size bound and a closure property of partial profiles: keeping the jobs on one explicit machine and moving all other jobs to the implicit machine preserves feasibility.


\begin{definition}[Axis-projection closure] \label{def:axis-closed}
A set $T\subseteq\mathbb R_{\geq0}^d$ is \emph{axis-projection closed} if $x_j\boldsymbol e_j\in T$ whenever $\boldsymbol x\in T$ and $j\in\{1,\ldots,d\}$.
\end{definition}

\begin{observation}
Unions and sums of axis-projection closed sets are axis-projection closed. Coordinatewise rounding preserves the property if it maps zero to zero.
\end{observation}

The leaf construction includes zero and all axis projections, so every set passed to the sumset trees has these properties. The next lemma extracts a repeated sumset by selecting vectors that occur in sufficiently many input sets. This selection preserves axis-projection closure and loses only a logarithmic factor in density. Under the stated size condition, the selected set contains a positive multiple of every coordinate vector and hence generates a full-dimensional lattice.

\begin{lemma}\label{lem:sumA_i-to-kA}
Let $A_1,\ldots,A_k\subseteq[0,\frac2\eps]^d\cap\mathbb Z^d$ be axis-projection closed sets containing zero. There are an integer $1\leq k'\leq k$ and an axis-projection closed set $B\subseteq[0,\frac2\eps]^d\cap\mathbb Z^d$ containing zero such that
\[
 k'B\subseteq A_1+\cdots+A_k, \qquad k'|B|\geq\frac{\sum_{i=1}^k|A_i|} {2(1+\lfloor\log k\rfloor)}.
\]
If, in addition, $\sum_i|A_i|>2k(1+\lfloor\log k\rfloor)(\frac2\eps+1)^{d-1}$, then $B$ contains a positive multiple of every coordinate vector.
\end{lemma}

\begin{proof}
For each vector, count the number of sets $A_i$ containing it. Group the vectors according to this number: for $0\leq r\leq\lfloor\log_2k\rfloor$, let $B_r$ contain those occurring at least $2^r$ and fewer than $2^{r+1}$ times. Summing these counts shows that some $r$ satisfies $2^r|B_r|\geq\sum_i|A_i|/(2(1+\lfloor\log k\rfloor))$. Fix such an $r$, set $k'=2^r$, and let $B$ contain all vectors that occur in at least $k'$ of the sets. Since $B_r\subseteq B$, the required size bound follows. Zero belongs to $B$ because it belongs to every $A_i$.

Take any $k'$ vectors of $B$, allowing repetitions. Assign them successively to distinct sets $A_i$ containing the assigned vector. Each vector occurs in at least $k'$ sets, so an unused containing set always exists. Choose zero from every remaining set. This proves $k'B\subseteq A_1+\cdots+A_k$.

If a vector belongs to $A_i$, all its axis projections also belong to $A_i$. Each projection therefore occurs at least as often as the vector itself. This proves that $B$ is axis-projection closed. Finally, the additional inequality and $k'\leq k$ imply $|B|>(\frac2\eps+1)^{d-1}$. A set in $[0,\frac2\eps]^d$ with one coordinate identically zero has at most $(\frac2\eps+1)^{d-1}$ points. Every coordinate is thus positive somewhere in $B$. For every $i\in[1,d]$, let $\beta_i:=\max_{\boldsymbol x\in B}x_i>0.$ Axis-projection closure implies $\beta_i\boldsymbol e_i\in B$.
\end{proof}

\subsection{Processing One Level}
Now we approximate $\cup_r(\Sigma_g S_{1,g}^{(r)})+\cdots+\cup_r(\Sigma_g S_{K,g}^{(r)})$ with additive error $\widetilde{O}(\boldsymbol{\kappa})$. 
We merge the sets by a tree structure. For each repetition, we process all $KG$ leaf sets simultaneously. The tree structure has at most $\lceil KG/2^h\rceil$ nodes at level $h$, where the leaves are at level zero. The next lemma processes a level until it either finishes or computes enough total size to form a dense certificate. When the number of nodes is odd, the unpaired node passes unchanged to the next level.

\begin{lemma}\label{lem:tree-compute}
    Let $h\geq0$ be an integer and $1\leq k\leq\lceil KG/2^h\rceil$. Let $J_1,\ldots,J_k$ be pairwise disjoint subsets of $J$. Suppose each $A_i$ contains $\boldsymbol{0}$, is axis-projection closed, lies in
    \[
    [0,\frac{2^{h+1}}{\eps}]^{d'}\times\prod_{i=d'+1}^d[0,\frac{2^{h+2}\kappa_i}{\kappa_{d'}\eps}]
    \]
and satisfies $A_i\subseteq_{\widetilde O(2^{h+1}\boldsymbol\kappa/\kappa_{d'})}\mathcal S(J_i)$. In $\widetilde O(|J|+\sum_i|A_i|+(1/\eps)^d)$ time, one can either
    \begin{itemize}
\item approximate every pair sum $A_{2i-1}+A_{2i}$, for $1\leq i\leq\lfloor k/2\rfloor$, by a set $B_i$ with additive error $\widetilde O(2^{h+1}\boldsymbol\kappa/\kappa_{d'})$, passing $A_k$ unchanged to the next level if $k$ is odd; or
\item compute such approximations for a selection $I'\subseteq\{1,\ldots,\lfloor k/2\rfloor\}$ such that $(\bigcup_{i\in I'}(J_{2i-1}\cup J_{2i}),\sum_{i\in I'}B_i)$ is a dense certificate for $J$.
\end{itemize}
\end{lemma}

We compute the pairwise sumsets until either all merges are completed or their total size exceeds a threshold. In the latter case, we select sufficiently many large sumsets supported on jobs of small total work. We then apply the additive-combinatorial result to obtain a $\boldsymbol\kappa$-grid, yielding a dense certificate.

\begin{proof}
The case $k=1$ requires no merge. Assume $k\geq2$. For fixed $d$, the choice of $d'$ gives $\kappa_{d'}/\kappa_1=\widetilde O(1)$ and hence $KG/\kappa_1=\widetilde O(1)$. Use the rounding spacings
\[
\boldsymbol\gamma=\left(2^{h+1},\ldots,2^{h+1},\frac{2^{h+2}\kappa_{d'+1}}{\kappa_{d'}},\ldots,\frac{2^{h+2}\kappa_d}{\kappa_{d'}}\right),\qquad \widetilde A_i=\{\lceil\mathbf a/\boldsymbol\gamma\rceil:\mathbf a\in A_i\}.
\]
Each $\widetilde A_i$ lies in $[0,1/\eps]^d\cap\mathbb Z^d$, contains $\boldsymbol{0}$, and is axis-projection closed. Compute $\widetilde B_i=\widetilde A_{2i-1}+\widetilde A_{2i}$ using Lemma~\ref{lem:sparst-fft}, and set $B_i=\boldsymbol\gamma\widetilde B_i$. The pairwise error is at most $2\boldsymbol\gamma=\widetilde O(2^{h+1}\boldsymbol\kappa/\kappa_{d'})$, and $B_i\subseteq[\mathbf0,2\boldsymbol\gamma/\eps]$, the required range at level $h+1$. An unpaired node already lies in this range and incurs no new error.

Stop when the cumulative output size reaches
\[
T=C\frac{KG}{\kappa_1}(1+\lceil\log k\rceil)^2\max\{(2/\eps+1)^d,\ k(2/\eps+1)^{d-1}+1\},\qquad C=384\cdot3^dd^{d+2}(d+1).
\]
If this never occurs, the first outcome holds. Otherwise, sort the computed sets by nonincreasing size. The bound $\sum_{r=1}^k1/r\leq1+\lceil\log k\rceil$ gives a prefix $I$ with $|I|\min_{i\in I}|\widetilde B_i|\geq T/(1+\lceil\log k\rceil)$.

Since $|\widetilde B_i|\leq(2/\eps+1)^d$, we have $|I|\geq CKG(1+\lceil\log k\rceil)/\kappa_1$. Choose the $\lfloor\kappa_1|I|/(8(d+1)KG)\rfloor$ pairs in $I$ with smallest total work $\Sigma(J_{2i-1}\cup J_{2i})$, and call their index set $I'$. Rounding down loses at most a factor of two, so
\[
|I'|\min_{i\in I'}|\widetilde B_i|\geq\frac{C(1+\lceil\log k\rceil)}{16(d+1)}\max\{(2/\eps+1)^d,\ k(2/\eps+1)^{d-1}+1\}.
\]
The selected job sets are disjoint and no heavier on average than those indexed by $I$. Their total work is therefore at most $\kappa_1\Sigma(J)/(8(d+1)KG)\leq\Sigma(J)/(2d+2)$.

Apply Lemma~\ref{lem:sumA_i-to-kA} to the selected sets. It gives $k'\leq|I'|$ and $B'$ such that
\[
k'B'\subseteq\sum_{i\in I'}\widetilde B_i,\qquad k'|B'|\geq\frac{C}{32(d+1)}(2/\eps+1)^d=12\cdot3^dd^{d+2}(2/\eps+1)^d.
\]
The second term in the maximum ensures the lemma's strict size condition, so $B'$ contains a positive multiple of every coordinate vector and generates a full-dimensional lattice. Theorem~\ref{thm:KAcontainsAP-rect}, with side bounds $2/\eps+1$, now gives a progression in $k'B'$. Retain the coefficients $0\leq z_j\leq2/\eps+1$ and rescale by $\boldsymbol\gamma$ to obtain a grid in $\sum_{i\in I'}B_i$ with $2/\eps+1$ steps and spacing $\delta_j\geq1$ in each coordinate.

Since $k\leq\lceil KG/2^h\rceil$ and $k\geq2$, there are at most $KG/2^h$ pairs. Thus $|I'|\leq\kappa_1/(8(d+1)2^h)$. Together with $\gamma_j\leq2^{h+2}\kappa_j/\kappa_1$ and $d\geq1$, this gives
\[
\sum_{i\in I'}B_i\subseteq[\mathbf0,2|I'|\boldsymbol\gamma/\eps]\subseteq[\mathbf0,\boldsymbol\kappa/\eps].
\]
The grid has a nonnegative base point, so its upper endpoints imply $\delta_j\leq\kappa_j/(2+\eps)<\kappa_j$. Each side has length at least $2/\eps+1>2/\eps-1$. Hence it is a $\boldsymbol\kappa$-grid. By the input and rounding guarantees, its representing sum approximates partial schedules on the selected jobs with total error $\widetilde O(|I'|2^{h+1}\boldsymbol\kappa/\kappa_{d'})=\widetilde O(\boldsymbol\kappa)$. Combined with the work bound, this proves the second outcome.

Rounding and computing job-set weights take $O(|J|+\sum_i|A_i|)$ time. The cumulative output size can exceed the stopping threshold by at most $(2/\eps+1)^d$, so convolution and selection take $\widetilde O(\sum_i|A_i|+T)$ time. Since $k\leq KG=\widetilde O(1/\eps)$ and $KG/\kappa_1=\widetilde O(1)$, we have $T=\widetilde O((1/\eps)^d)$, proving the running-time bound.
\end{proof}

\subsection{Putting Things Together}
We now apply the preceding lemma throughout the trees. 
Whenever the algorithm finds a dense certificate, we retain only its selected nodes and continue merging them at subsequent levels. After reaching the root, we apply Lemma~\ref{lem:extend-dense-certificate} to extend the resulting dense certificate to approximate the entire target box.

\begin{lemma}\label{lem:sumset-computing}
Suppose that all leaf sets $S_{\ell,g}^{(r)}$ in Algorithm~\ref{alg:color-coding} are available. Write $S_\ell=\bigcup_{r=1}^R(S_{\ell,1}^{(r)}+\cdots+S_{\ell,G}^{(r)})$ and $S=S_1+\cdots+S_K$ for the corresponding exact set expressions. In $\widetilde O(|J|+(1/\eps)^d)$ time, one can compute either an approximation to $S$ with additive error $\widetilde O(\boldsymbol\kappa)$, or an approximation to $\mathcal S(J,[\boldsymbol\kappa/\eps, (2d+1)\boldsymbol\kappa/(2d\eps)))$ with the same error bound. 
\end{lemma}

\begin{proof}
Each leaf approximates a subset of $\mathcal{S}(J^{(r)}_{\ell,g})$ with additive error $\widetilde O(\boldsymbol\kappa/\kappa_{d'})$. By construction, each $S_{\ell,g}^{(r)}$ contains $\boldsymbol{0}$ and is axis-projection closed. Its range is given by Lemma~\ref{lem:leaf-sets}. These satisfy the hypotheses needed at level zero of Lemma~\ref{lem:tree-compute}. Thus we compute the sumsets by Lemma~\ref{lem:tree-compute} in a tree structure.
Process the bottom $\log_2G$ levels separately for each repetition. Then take the union over repetitions and continue through the tree on the $K$ subsets. Pair sums double the coordinate ranges, so the range hypotheses continue to hold at every level.

Suppose first that every call computes all pair sums. At level $h$, a merge adds additive error $\widetilde O(2^{h+1}\boldsymbol\kappa/\kappa_{d'})$. There are at most $\lceil KG/2^h\rceil$ nodes in a tree at that level, so the combined contribution of that level to a root is $\widetilde O(KG\boldsymbol\kappa/\kappa_{d'}) =\widetilde O(\boldsymbol\kappa)$. Unions introduce no further error. Summing over $O(\log(KG))$ levels gives an approximation to the exact expression $S$ with additive error $\widetilde O(\boldsymbol\kappa)$. 

If a call instead finds a dense certificate, keep its selected pair nodes and discard all other nodes. If the selection occurs before the unions over repetitions, keep only that repetition. Continue the merges on the selected nodes. This retains the level bounds, the coordinate ranges, and disjointness of the underlying job sets. Another dense outcome may reduce the selection further; the same rule can be applied again.

Consider the last dense certificate. At that point the represented sum contains a $\boldsymbol\kappa$-grid, and the selected jobs have total size at most $\Sigma(J)/(2d+2)$. By the same calculation, the subsequent merges approximate this sum with error $\widetilde O(\boldsymbol\kappa)$. The final output set, with the selected jobs, is therefore a dense certificate for $J$. Lemma~\ref{lem:extend-dense-certificate} extends it to approximate $\mathcal S(J,[\boldsymbol\kappa/\eps, (2d+1)\boldsymbol\kappa/(2d\eps)))$ with additive error $\widetilde O(\boldsymbol\kappa)$.

At every level, the stopping rule limits the stored output size to $\widetilde O((1/\eps)^d)$. The leaves satisfy the same total-size bound by Lemma~\ref{lem:leaf-sets}. There are only polylogarithmically many levels and repetitions, so their total cost is $\widetilde O(|J|+(1/\eps)^d)$.
\end{proof}

It remains to compute the leaf sets $S_{\ell,g}^{(r)}$. We do so recursively, reducing the computation of certain leaf sets to complete-profile problems on fewer machines.
Then we can solve the complete-profile instance in $\widetilde O(|J|+(1/\eps)^{m-1})$ time.

\begin{lemma}\label{lem:complete-profile-algorithm}
Every admissible complete-profile instance $(J,\boldsymbol t,q)$ on $m\geq1$ machines can be approximately solved in $\widetilde O(|J|+(1/\eps)^{m-1})$ time.
\end{lemma}

\begin{proof}
We induct on $m$. For one machine, the sole profile is $\Sigma(J)$, which can be computed and tested directly. Suppose $m\geq2$. Lemma~\ref{lem:reduce-to-partial-profile problem} reduces the instance to polylogarithmically many partial-profile instances on at most $m-1$ explicit machines. Fix one on $d$ explicit machines and apply Algorithm~\ref{alg:color-coding}.

If $d'=d$, its leaves are formed directly. Otherwise, every recursive instance has $d-d'+1$ machines, strictly fewer than the original instance. Its jobs are still integers in $[1/\eps,2/\eps)$, its job count is $O(1/\eps)$, and its positive targets are $O(1/\eps^2)$. Empty job sets are handled directly. All remaining calls are therefore admissible, so the induction hypothesis applies.

There are at most $R(KG+|J|)$ recursive calls, each with output cost $\widetilde O((1/\eps)^{d-d'})$. Since $K,|J|=O(1/\eps)$, their total output cost is $\widetilde O((1/\eps)^d)$. Lemma~\ref{lem:leaf-sets} and Lemma~\ref{lem:sumset-computing} then account for leaf assembly and all merges within $\widetilde O(|J|+(1/\eps)^d)$ time.

Suppose Lemma~\ref{lem:sumset-computing} computes a set $\widetilde{S}$ that approximates the root set. Every reported vector is close to a feasible partial profile: the chosen leaf vectors use disjoint job sets, and the merging operations preserve this reverse guarantee within the accumulated error. By Lemma~\ref{lem:random-partition}, for any fixed target profile, $\widetilde{S}$ contains an approximation with probability at least $1-q$. Use failure parameter $q/(\prod_{i=1}^d(1+\lceil(2d+1)\kappa_i/(2d\eps)\rceil))$ in the construction. A union bound shows that $\widetilde{S}$ approximates $\mathcal S(J,[\boldsymbol\kappa/\eps, (2d+1)\boldsymbol\kappa/(2d\eps)))$ with probability at least $1-q$. For fixed $d$, $\prod_{i=1}^d(1+\lceil(2d+1)\kappa_i/(2d\eps)\rceil)$ is polynomial in $1/\eps$, so the smaller failure parameter changes only logarithmic factors in the running time.
If a dense certificate is found, its extension already solves the instance. 
\end{proof}

Combining Lemma~\ref{lem:complete-profile-algorithm} with Lemma~\ref{lem:reduction-to-makespan} proves Theorem~\ref{thm:main}. Choosing the total failure parameter as an inverse polynomial in $n/\eps$ gives the stated success probability.

\section{Additive Combinatorics Results}\label{sec:additive-combinatorics-result}
We now prove Theorem~\ref{thm:KAcontainsAP-rect}.
For a finite set $A\subseteq\mathbb Z^d$, write $\mathcal L(A):=\operatorname{span}_{\mathbb Z}(A)$.
Recall that $kA$ denotes the $k$-fold sumset of $A$, where $k$ is a positive integer.
We show that if $k|A|$ is at least a sufficiently large constant multiple of the volume of the bounding box of $A$, then $kA$ contains a large multidimensional arithmetic progression. Moreover, we show that the length is $N_i$ in the direction of the basis vector $\vec e_i$.

\thmKAcontainsAP*

We prove Theorem~\ref{thm:KAcontainsAP-rect} in two steps. First, we choose $d$ suitable linearly independent vectors from $A$ and let $\Lambda$ be the lattice they generate. This lattice plays the role of modulus. Then we show that, for a suitable integer $k_1$, the sumset $k_1A$ contains a representative of every coset of $\Lambda$ in $Z$. Subsequently, we add further elements of $A$ to cover all points of $Z$ in a translated parallelepiped large enough to contain the required progression.

\subsection{Symmetry Sets and Barycentric Spanners}

For a full-rank lattice $\Lambda\subseteq\mathbb Z^d$, two vectors $\vec a,\vec b\in\mathbb Z^d$ are congruent modulo $\Lambda$ if their difference belongs to $\Lambda$. We denote the residue class of $\vec a$ by $\vec a\bmod\Lambda$.
For $A\subseteq\mathbb Z^d$, $A\bmod\Lambda$ denotes the distinct residue classes represented by vectors in $A$. We write $\mathbb Z_{\Lambda}:=\mathbb Z^d\bmod\Lambda$.

We first introduce the symmetry set of a subset of an abelian group.
It consists of all group elements whose addition leaves the subset
unchanged. These elements can be viewed as periods of the subset.
\begin{definition}[Symmetry sets]
For a subset $X$ of an abelian group $G$, its symmetry set is the subgroup
\[
\operatorname{Sym}_G(X):=\{g\in G:X+g=X\}.
\]
For $A\subseteq\mathbb Z^d$ and a full-rank lattice $\Lambda\subseteq\mathbb Z^d$, we write
\[
\operatorname{Sym}_{\mathbb Z_{\Lambda}}(A):=\operatorname{Sym}_{\mathbb Z_{\Lambda}}(A\bmod\Lambda).
\]
The corresponding lattice in $\mathbb Z^d$ is denoted by
\[
\widehat{\operatorname{Sym}}_{\mathbb{Z}_{\Lambda}}(A)
:=\{\vec g\in\mathbb Z^d:\vec g\bmod\Lambda\in\operatorname{Sym}_{\mathbb Z_{\Lambda}}(A)\}.
\]
\end{definition}

Our main tool is the following corollary of Kneser's theorem, obtained by iteratively applying Theorem~\ref{thm:kneser} in $\mathbb Z_{\Gamma}$.

\begin{restatable}{corollary}{corKneserSumsets}\label{coro:kneser2}
    Let $\Gamma\subseteq\mathbb Z^d$ be a full-rank lattice, let $m\ge1$ be an integer, and let $S_1,\ldots,S_m$ be nonempty sets of vectors in $\mathbb Z^d$. Set $S:=S_1+\cdots+S_m$. Then
    \[
        |S \bmod \Gamma|\ge |S_1 \bmod \Gamma| + \cdots + |S_m \bmod \Gamma| - (m-1)|\operatorname{Sym}_{\mathbb Z_{\Gamma}}(S)|.
    \]
\end{restatable}
\begin{proof}
(See Appendix~\ref{app:additive-proofs}.)
\end{proof}

We next state two basic facts about groups that will be used in the proof of Lemma~\ref{lem:HitResidues}.
\begin{restatable}{lemma}{lemStabRepeat}\label{lem:stab-repeat}
Let $A\subseteq\mathbb Z^d$, and let $\Lambda\subseteq\mathbb Z^d$ be a full-rank lattice. Then
\[
|A\bmod\Lambda|
=|A\bmod\widehat{\operatorname{Sym}}_{\mathbb{Z}_{\Lambda}}(A)|\,
|\operatorname{Sym}_{\mathbb Z_{\Lambda}}(A)|.
\]
\end{restatable}

\begin{proof}
(See Appendix~\ref{app:additive-proofs}.)
\end{proof}

\begin{restatable}{lemma}{lemSumHalfGroup}\label{lem:sum-half-group}
Let $A$ be a subset of a finite abelian group $G$. If $|A|>|G|/2$, then $A+A=G$.
\end{restatable}
\begin{proof}
(See Appendix~\ref{app:additive-proofs}.)
\end{proof}

To find a lattice whose basis defines a parallelepiped containing all vectors in $A$, we introduce the concept of barycentric spanners. 
\begin{definition}[Barycentric spanner]
Let \(A\subseteq \mathbb{R}^d\).
A set of $d$ linearly independent vectors
\(
    B=\{\vec b_1,\ldots,\vec b_d\}\subseteq A
\)
is called a \emph{barycentric spanner} of \(A\) if 
\[
    A\subseteq
    \left\{
        \sum_{i=1}^d x_i\vec b_i:
        |x_i|\le 1
    \right\}.
\]
\end{definition}

\begin{lemma}[\cite{AK08}]\label{lem:spanner}
For every finite set \(A\subseteq\mathbb{R}^d\) containing \(d\)
linearly independent vectors, there exists a subset \(B\subseteq A\)
that is a barycentric spanner of \(A\).
\end{lemma}

\subsection{Covering All Residue Classes}
Throughout this section, we assume that $A$ is contained in a full-rank lattice $Z$ such that $|A\bmod\Lambda'|\ge 2$ for every proper sublattice $\Lambda'\subsetneq Z$.
For intuition, one may consider the special case $Z=\mathbb Z^d$, where $\det(Z)=1$.

Our goal is to derive a bound on $k$ such that $kA$ hits every residue class modulo a lattice $\Lambda$ generated by a barycentric spanner of $A$. We first establish such a bound for a general full-rank sublattice $\Lambda\subseteq Z$, and then apply it to our specific choice of $\Lambda$.

\begin{lemma}\label{lem:HitResidues}
Let $Z\subseteq\mathbb Z^d$ be a full-dimensional lattice, $\Lambda\subseteq Z$ a full-rank lattice, and $A\subseteq Z$. Suppose that
(1) $0\in A\bmod\Lambda$;
(2) $\lfloor k/2\rfloor |A\bmod\Lambda|\ge\det(\Lambda)/\det(Z)$;
(3) $|A\bmod\Lambda'|\ge 2$ for every proper sublattice $\Lambda'\subsetneq Z$.
Then $kA\equiv Z\pmod\Lambda$.
\end{lemma}
\begin{proof}
Let $k'=\lfloor \frac{k}{2} \rfloor$. 
Consider the group $G=Z\bmod\Lambda$. We have $|G|=\det(\Lambda)/\det(Z)$.
Since $0\in A\bmod\Lambda$, we have $2k'A\bmod\Lambda\subseteq kA\bmod\Lambda$.
By Lemma~\ref{lem:sum-half-group}, it suffices to show that $|k'A \bmod \Lambda|> \frac{\det(\Lambda)}{2\det(Z)}$. 

By Corollary~\ref{coro:kneser2} and the fact that $k'A\bmod \Lambda=k'(A\bmod \Lambda)\bmod \Lambda$, we have
\[
|k'A \bmod \Lambda|\ge k'|A \bmod \Lambda|-(k'-1)|\operatorname{Sym}_{\mathbb Z_{\Lambda}}(k'A)|\ge \frac{\det(\Lambda)}{\det(Z)}-(k'-1)|\operatorname{Sym}_{\mathbb Z_{\Lambda}}(k'A)|.
\]
Suppose that $|k'A \bmod \Lambda|\le \frac{\det(\Lambda)}{2\det(Z)}$. We have
\begin{align}\label{eq:kAmodKneser}
(k'-1)|\operatorname{Sym}_{\mathbb Z_{\Lambda}}(k'A)|\ge \frac{\det(\Lambda)}{2\det(Z)}.
\end{align}
Write $\mathbb S:=\widehat{\operatorname{Sym}}_{\mathbb{Z}_{\Lambda}}(k'A)$ for the corresponding symmetry lattice. Since $0\in k'A\bmod\Lambda$ and $\operatorname{Sym}_{\mathbb Z_{\Lambda}}(k'A)$ is a subgroup of $Z\bmod\Lambda$, we have $\Lambda\subseteq\mathbb S\subseteq Z$. Moreover, $\mathbb{S}\subsetneq Z$, because otherwise $k'A\bmod\Lambda=Z\bmod\Lambda$ and we are done. Hence
\begin{align}\label{eq:AonSymGe2}
|A \bmod \mathbb{S}|\ge 2.
\end{align}
\begin{claim}
$|k'A \bmod \mathbb{S}|\ge k'+1.$
\end{claim}

\begin{proof} By Corollary~\ref{coro:kneser2}, we have $$
|k'A \bmod \mathbb{S}|\ge k'|A \bmod \mathbb{S}|-(k'-1)|\operatorname{Sym}_{\mathbb Z_{\mathbb{S}}}(k'A)|.
$$
Next, we show that $|\operatorname{Sym}_{\mathbb Z_{\mathbb{S}}}(k'A)|=1$. Otherwise, there exists a vector $\vec h\in Z\setminus\mathbb S$ such that $$
\vec{h}+k'A \equiv k'A  \pmod {\mathbb{S}}.
$$
Since $\mathbb{S}$ is a superlattice of $\Lambda$, we have 
$$
\vec{h}+k'A+\mathbb{S}\equiv k'A +\mathbb{S}\pmod {\Lambda}.
$$
Since $\mathbb S\bmod\Lambda=\operatorname{Sym}_{\mathbb Z_{\Lambda}}(k'A)$, we have
$$
\vec{h}+k'A\equiv k'A \pmod \Lambda,
$$
which implies that $\vec{h}\bmod\Lambda\in\operatorname{Sym}_{\mathbb Z_{\Lambda}}(k'A)$, hence $\vec{h}\in\mathbb{S}$. This contradicts $\vec h\notin\mathbb S$.
Therefore, by inequality \eqref{eq:AonSymGe2}, we have
$$
|k'A \bmod \mathbb{S}|\ge 2k'-(k'-1)=k'+1.
$$
\end{proof}

By Lemma~\ref{lem:stab-repeat}, we have $$|k'A \bmod \Lambda|= |k'A\bmod \mathbb{S}|\cdot|\operatorname{Sym}_{\mathbb Z_{\Lambda}}(k'A)|\ge (k'+1)|\operatorname{Sym}_{\mathbb Z_{\Lambda}}(k'A)|.$$
Combining this bound with inequality \eqref{eq:kAmodKneser}, we have
$$
|k'A \bmod \Lambda|\ge  (k'+1)|\operatorname{Sym}_{\mathbb Z_{\Lambda}}(k'A)|> (k'-1)|\operatorname{Sym}_{\mathbb Z_{\Lambda}}(k'A)|\ge \frac{\det(\Lambda)}{2\det(Z)}.
$$
This gives $|k'A \bmod \Lambda|> \frac{\det(\Lambda)}{2\det(Z)}$.
\end{proof}

Next, we choose an appropriate lattice $\Lambda$ to serve as the modulus. Specifically, we let $\Lambda$ be the lattice generated by a barycentric spanner of $A$. The following lemma gives a bound on $k$ that guarantees $kA\equiv Z\pmod{\Lambda}$.

\begin{lemma}\label{lem:kAMod}
Let $Z\subseteq\mathbb Z^d$ be a full-dimensional lattice. Let $A=\{\vec{a}_1,\dots,\vec{a}_n\}\subseteq Z$ be such that $|A\bmod \Lambda'|\ge 2$ for any proper lattice $\Lambda'\subsetneq Z$.
Then there exist $d$ vectors $\vec{b}_1,\dots,\vec{b}_d\in A$ spanning a full-rank sublattice
\[
\Lambda:=\mathrm{span}_{\mathbb Z}\{\vec{b}_1,\dots,\vec{b}_d\}\subseteq Z,
\]
and there exists an integer
\[
k \ =\ 2  \cdot 3^d\ \Bigl\lceil\frac{\det(\Lambda)}{|A|\det(Z)}\Bigr\rceil
\]
such that
\[
    kA\bmod \Lambda\ =\ Z\bmod\Lambda .
\]
\end{lemma}

\begin{proof}
    The hypothesis implies that $A$ contains $d$ linearly independent vectors: otherwise $A$ would lie in a proper full-rank sublattice of $Z$. By Lemma~\ref{lem:spanner}, we can find $d$ vectors $\vec{b}_1,\dots,\vec{b}_d$ of $A$ such that
\begin{equation}\label{eq:Aindbox}
    A\subseteq
    \left\{
        \sum_{i=1}^d x_i\vec{b}_i:
        |x_i|\le 1
    \right\}.
\end{equation}

Next, we bound $|A\bmod \Lambda|$.
For any $a_0\in \{\sum_{i=1}^{d} x_i \vec{b}_i: x_i\in [0,1)\}$, we have
\[
\Bigl|(a_0+\Lambda) \cap A\Bigr|\le \Bigl|(a_0+\Lambda) \cap  \Bigl\{\sum_{i=1}^{d} x_i \vec{b}_i: x_i\in [-1,1]\Bigr\}\Bigr|\le 3^d, 
\]
and hence
\begin{equation}\label{eq:SublatticeLB}
|A \bmod \Lambda|\ge \frac{|A|}{3^d}.
\end{equation}

Then we can apply Lemma~\ref{lem:HitResidues}.
Condition~1 holds because $\vec b_1\in A\cap\Lambda$, and Condition~3 holds by assumption.
To ensure Condition~(2), choose an integer
\[
k:= 2 \cdot 3^d\ \Bigl\lceil\frac{\det(\Lambda)}{|A|\det(Z)}\Bigr\rceil.
\]
Then by \eqref{eq:SublatticeLB},
\[
\lfloor\frac{k}{2}\rfloor|A \bmod \Lambda|\ \ge\  3^d\ \frac{\det(\Lambda)}{|A|\det(Z)}\cdot\frac{|A|}{3^d}
=\frac{\det(\Lambda)}{\det(Z)},
\]
so Condition~2 holds.
The lemma yields
\(
    kA \bmod \Lambda=Z\bmod\Lambda,
\)
as desired.
\end{proof}

\subsection{Constructing a Box in the Sumset}

The following lemma shows how large an axis-aligned box in the coordinate directions can be contained in a parallelepiped spanned by a lattice basis.
\begin{restatable}{lemma}{lemBasisInBox}\label{lem:basisinbox}\label{lem:basisinbox-rect}
Let $N_1,\ldots,N_d>0$, and let $\vec b_1,\ldots,\vec b_d\in\prod_{i=1}^d[-N_i,N_i]$ be linearly independent. Write $\Phi=\prod_{i=1}^dN_i$. These vectors generate the lattice $\Lambda=\operatorname{span}_{\mathbb Z}\{\vec b_1,\ldots,\vec b_d\}$. Then
\[
    \left\{\sum_{i=1}^d x_i\vec e_i:
    |x_i|\le\frac{N_i\det(\Lambda)}{d^d\Phi}\text{ for every }i\right\}
    \subseteq
    \left\{\sum_{j=1}^d t_j\vec b_j:|t_j|\le1\text{ for every }j\right\}.
\]
\end{restatable}
\begin{proof}
(See Appendix~\ref{app:additive-proofs}.)
\end{proof}
Lemma~\ref{lem:kAMod} shows that $kA$ covers all residue classes modulo the lattice generated by the barycentric spanner. Here we use a few more copies of $A$ to cover all points in a parallelepiped spanned by the barycentric spanner. We then use a few more copies to ensure that the parallelepiped is large enough. Finally, we use Lemma~\ref{lem:basisinbox-rect} to show that the parallelepiped contains a large box in the coordinate directions. 

\begin{proof}[Proof of Theorem~\ref{thm:KAcontainsAP-rect}]
Write $\Phi=\prod_iN_i$ for the volume of the coordinate box.
A barycentric spanner $\vec b_1,\ldots,\vec b_d$ of $A$ generates the sublattice
$\Lambda=\operatorname{span}_{\mathbb Z}\{\vec b_1,\ldots,\vec b_d\}$ of $Z$.
To cover every class of $Z\bmod\Lambda$, choose
\[
 k_1=2\left\lceil\frac{\det(\Lambda)}{|A\bmod\Lambda|\det(Z)}\right\rceil.
\]
Since $0\in A$ and $\mathcal L(A)=Z$, no proper sublattice of $Z$ contains $A$.
Lemma~\ref{lem:HitResidues} gives this coverage.
The spanner property bounds every $\vec v\in k_1A$ by
\[
 \vec v=\sum_{i=1}^d\alpha_i\vec b_i,
 \qquad |\alpha_i|\le k_1.
\]

Consider the half-open fundamental parallelepiped
\[
 P=\left\{\sum_{i=1}^d(k_1-\lambda_i)\vec b_i:
       0\le\lambda_i<1\right\}.
\]
Let $\vec y\in P\cap Z$. Since $k_1A\bmod\Lambda=Z\bmod\Lambda$ and $\vec y\in Z$, there exists a vector $\vec v\in k_1A$ such that
\(
\vec y\equiv\vec v\pmod\Lambda.
\)
Writing $\vec v=\sum_i\alpha_i\vec b_i$ as above, we obtain
\[
 \vec y=\vec v+\sum_{i=1}^d q_i\vec b_i,
 \qquad q_i=k_1-\lambda_i-\alpha_i\in\{0,\ldots,2k_1\}.
\]
Since $0,\vec b_1,\ldots,\vec b_d\in A$, this gives
$P\cap Z\subseteq(2d+1)k_1A$.
To extend $P$ far enough in each coordinate, choose
\[
 r=\left\lceil\frac{d^d\Phi\det(Z)}{\det(\Lambda)}\right\rceil.
\]
Adding at most $2r$ copies of each $\vec b_i$ now gives
\begin{equation}\label{eq:rect-expanded-domain}
 \left(P+\sum_{i=1}^d\{0,\vec b_i,\ldots,2r\vec b_i\}\right)\cap Z
 \subseteq\bigl((2d+1)k_1+2dr\bigr)A.
\end{equation}

In the basis $\vec b_1,\ldots,\vec b_d$, the set $P$ occupies
$(k_1-1,k_1]$ in each coordinate. Its translates on the left of
\eqref{eq:rect-expanded-domain} therefore fill
$(k_1-1,k_1+2r]$ in each coordinate.
Lemma~\ref{lem:basisinbox-rect} and the choice of $r$ show that every point of
$\prod_i[-N_i\det(Z),N_i\det(Z)]$ has basis coordinates in $[-r,r]$.
After shifting by $\vec s=(k_1+r)\sum_i\vec b_i$, these coordinates lie
in $[k_1,k_1+2r]$. Thus \eqref{eq:rect-expanded-domain} gives
\begin{equation}\label{eq:rect-box-in-sumset}
 \left(\vec s+\prod_{i=1}^d[-N_i\det(Z),N_i\det(Z)]\right)\cap Z
 \subseteq\bigl((2d+1)k_1+2dr\bigr)A.
\end{equation}
Moreover, $Z\subseteq\mathbb Z^d$ has index $\det(Z)$, so $\det(Z)\vec e_i\in Z$ for every $i$.
Thus the progression in the theorem lies in the left side of \eqref{eq:rect-box-in-sumset}.

It remains to show that $(2d+1)k_1+2dr\le k$.
By \eqref{eq:SublatticeLB} and $A\subseteq Z$, we have
\[
 \frac{|A|}{3^d}\le |A\bmod\Lambda|
 \le |Z\bmod\Lambda|
 =\frac{\det(\Lambda)}{\det(Z)}.
\]
Thus $|A|\le3^d\det(\Lambda)/\det(Z)$.
Also $|A|\le\prod_i(N_i+1)\le2^d\Phi$,
$\det(\Lambda)\le d!\Phi\le d^d\Phi$, and $\det(Z)\ge1$.
The definitions of $k_1$ and $r$ therefore give
\[
 k_1\le(2\cdot3^dd^d+2^{d+1})\frac{\Phi}{|A|},
 \qquad
 r\le(3^dd^d+2^d)\frac{\Phi}{|A|}.
\]
For $d\ge2$, we have $2^d\le d^d$ and hence
\[
\begin{aligned}
 (2d+1)k_1+2dr
 &\le3dk_1+2dr\\
 &\le8d(3^dd^d+2^d)\frac{\Phi}{|A|}\\
 &\le12\cdot3^dd^{d+2}\frac{\Phi}{|A|}\le k.
\end{aligned}
\]

When $d=1$, the spanner is $b_1=\max A\le N_1$ and $\Lambda=b_1\Z$.
Since $A\subseteq[0,b_1]$ and $0,b_1\in A$, only $0$ and $b_1$ share a residue class modulo $\Lambda$. Hence
\[
 |A\bmod\Lambda|=|A|-1,
 \qquad
 1\le |A|-1\le |Z\bmod\Lambda|
 =\frac{\det(\Lambda)}{\det(Z)}\le N_1.
\]
The definitions of $k_1$ and $r$ become
\[
 k_1=2\left\lceil\frac{\det(\Lambda)}{(|A|-1)\det(Z)}\right\rceil,
 \qquad
 r=\left\lceil\frac{N_1\det(Z)}{\det(\Lambda)}\right\rceil.
\]
Hence
\[
 \begin{aligned}
 3k_1+2r
 &\le\frac{6\det(\Lambda)}{(|A|-1)\det(Z)}
      +\frac{2N_1\det(Z)}{\det(\Lambda)}+8\\
 &\le\frac{16N_1}{|A|-1}\le\frac{32N_1}{|A|}\le k.
 \end{aligned}
\]
Since $0\in A$, every sum with at most $k$ terms can be padded to exactly $k$ terms.
\end{proof}

\section{Conclusion}\label{sec:conclusion}
We presented a randomized FPTAS for makespan minimization on a fixed number $m$ of related machines and extended it to minimizing or maximizing any fixed nonnegative, coordinatewise nondecreasing, well-behaved function of the machine loads. The algorithm runs in $\widetilde O(n+(1/\eps)^{m-1})$ time and succeeds with probability at least $1-(n/\eps)^{-O(1)}$. 

As a tool for proving our algorithmic result, we established a multidimensional additive-combinatorial theorem showing that, under suitable density and full-dimensionality conditions, a repeated sumset contains a rectangular arithmetic progression that is sufficiently long in each coordinate direction. This theorem may be of independent interest.

To the best of our knowledge, this is the first work to extend the framework from Subset Sum to scheduling. A natural next question is whether our approach can be extended to unrelated machines. It also remains open how to adapt this approach to scheduling problems with release dates.

\paragraph{AI methodology:} We used GPT-6 Astra to assist with extending our algorithms to general load objectives. This assistance materially affected Appendix~\ref{sec:other-objects}. The authors verified the correctness and originality of all content, including the references.

\appendix
\section{Missing Proofs in Section~\ref{sec:additive-combinatorics-result}}
\label{app:additive-proofs}

\corKneserSumsets*

\begin{proof}
The case $m=1$ is immediate. For $m\ge2$, let $B_j:=S_1+\cdots+S_j$ for $1\le j\le m$. Applying Theorem~\ref{thm:kneser} to $B_{j-1}\bmod\Gamma$ and $S_j\bmod\Gamma$ gives, for $2\le j\le m$,
\[
|B_j\bmod\Gamma|
\ge |B_{j-1}\bmod\Gamma|+|S_j\bmod\Gamma|
-|\operatorname{Sym}_{\mathbb Z_{\Gamma}}(B_j)|.
\]
For $1\le j<m$, let $\vec g\in\mathbb Z^d$ satisfy $\vec g\bmod\Gamma\in\operatorname{Sym}_{\mathbb Z_{\Gamma}}(B_j)$. Then
\[
\begin{aligned}
(S+\vec g)\bmod\Gamma
&=\bigl((B_j+\vec g)+S_{j+1}+\cdots+S_m\bigr)\bmod\Gamma\\
&=\bigl(B_j+S_{j+1}+\cdots+S_m\bigr)\bmod\Gamma
=S\bmod\Gamma.
\end{aligned}
\]
Thus $\vec g\bmod\Gamma\in\operatorname{Sym}_{\mathbb Z_{\Gamma}}(S)$, proving that
\(
\operatorname{Sym}_{\mathbb Z_{\Gamma}}(B_j)
\subseteq\operatorname{Sym}_{\mathbb Z_{\Gamma}}(S).
\)
This inclusion also holds for $j=m$, since $B_m=S$. Summing the inequalities above therefore yields
\[
|S\bmod\Gamma|
\ge\sum_{i=1}^m|S_i\bmod\Gamma|
-\sum_{j=2}^m|\operatorname{Sym}_{\mathbb Z_{\Gamma}}(B_j)|
\ge\sum_{i=1}^m|S_i\bmod\Gamma|
-(m-1)|\operatorname{Sym}_{\mathbb Z_{\Gamma}}(S)|.
\]
\end{proof}

\lemStabRepeat*

\begin{proof}
Choose $R\subseteq A$ containing exactly one representative of each class in $A\bmod\widehat{\operatorname{Sym}}_{\mathbb{Z}_{\Lambda}}(A)$. By the definition of $\widehat{\operatorname{Sym}}_{\mathbb{Z}_{\Lambda}}(A)$,
\[
\begin{aligned}
A\bmod\Lambda&=(A+\widehat{\operatorname{Sym}}_{\mathbb{Z}_{\Lambda}}(A))\bmod\Lambda\\
&=\bigcup_{\vec r\in R}\bigl((\vec r+\widehat{\operatorname{Sym}}_{\mathbb{Z}_{\Lambda}}(A))\bmod\Lambda\bigr).
\end{aligned}
\]
The sets in this union are disjoint because the representatives in $R$ are distinct modulo $\widehat{\operatorname{Sym}}_{\mathbb{Z}_{\Lambda}}(A)$ and $\Lambda\subseteq\widehat{\operatorname{Sym}}_{\mathbb{Z}_{\Lambda}}(A)$. Each set has $|\widehat{\operatorname{Sym}}_{\mathbb{Z}_{\Lambda}}(A)\bmod\Lambda|=|\operatorname{Sym}_{\mathbb Z_{\Lambda}}(A)|$ elements. Therefore,
\[
|A\bmod\Lambda|
=|R|\,|\widehat{\operatorname{Sym}}_{\mathbb{Z}_{\Lambda}}(A)\bmod\Lambda|
=|A\bmod\widehat{\operatorname{Sym}}_{\mathbb{Z}_{\Lambda}}(A)|\,
|\operatorname{Sym}_{\mathbb Z_{\Lambda}}(A)|.
\]
\end{proof}

\lemSumHalfGroup*

\begin{proof}
    Let $A^c=G\setminus A$. For any $g\in G$, if $g\notin A+A$, then $g-A\subseteq A^c$. Hence $|A^c|\ge |A|>|G|/2$. This is a contradiction.
\end{proof}

\lemBasisInBox*

\begin{proof}
Let $B=(\vec b_1,\ldots,\vec b_d)$, so that $|\det(B)|=\det(\Lambda)$, and write
\[
P=\left\{\sum_{k=1}^d t_k\vec b_k:|t_k|\le1\text{ for every }k\right\}.
\]
Fix a point $\vec x$ in the box on the left. We show that $\vec x$ lies between every pair of opposite facets of $P$.
Fix $j$. Setting $t_j=1$ gives the facet
\[
F_j^+=\left\{\vec b_j+\sum_{k\ne j}t_k\vec b_k:|t_k|\le1\text{ for every }k\ne j\right\}.
\]
Its directions are spanned by the other $d-1$ vectors $\vec b_k$, $k\ne j$, and the opposite facet $F_j^-$ is obtained by replacing $\vec b_j$ with $-\vec b_j$. To determine whether $\vec x$ lies between these facets, we measure its position in a direction normal to both of them.

We construct such a normal vector from the cofactors in column $j$ of $B$. Let $B^{(i,j)}$ denote the matrix obtained by deleting row $i$ and column $j$, and set
\[
C_{ij}=(-1)^{i+j}\det(B^{(i,j)}),
\qquad
\vec n_j=(C_{1j},\ldots,C_{dj})^{\mathsf T}.
\]
The inner product $\vec n_j\cdot\vec b_k$ is the determinant of the matrix obtained by replacing column $j$ of $B$ with $\vec b_k$. For $k\ne j$, this matrix has two equal columns, so the inner product is zero. For $k=j$, it equals $\det(B)\ne0$. Thus $\vec n_j$ is a nonzero normal vector to $F_j^+$ and $F_j^-$. 

On $F_j^+$, the inner product with $\vec n_j$ equals $\det(B)$; on $F_j^-$, it equals $-\det(B)$. Since $|\det(B)|=\det(\Lambda)$, proving that our fixed point $\vec x$ lies between the hyperplanes containing these two facets is equivalent to proving the following inequality:
\[
|\vec n_j\cdot\vec x|\le\det(\Lambda).
\]

To bound this inner product, recall that every entry in row $k$ of $B$ has absolute value at most $N_k$. Each term in the determinant expansion of $B^{(i,j)}$ takes one entry from every remaining row, so its absolute value is at most $\prod_{k\ne i}N_k=\Phi/N_i$. There are $(d-1)!$ such terms, and hence
\[
|C_{ij}|\le\frac{(d-1)!\Phi}{N_i}.
\]
Combining this estimate with the defining bounds on $\vec x$ gives
\[
\begin{aligned}
|\vec n_j\cdot\vec x|
&\le\sum_{i=1}^d|C_{ij}|\,|x_i|\\
&\le\sum_{i=1}^d
\frac{(d-1)!\Phi}{N_i}
\frac{N_i\det(\Lambda)}{d^d\Phi}
=\frac{d!}{d^d}\det(\Lambda)
\le\det(\Lambda).
\end{aligned}
\]
Therefore $\vec x$ lies between $F_j^+$ and $F_j^-$. Since this holds for every $j$, the point $\vec x$ belongs to $P$, proving the desired inclusion.
\end{proof}

\section{Higher-Dimensional Frobenius Problem}
\label{sec:high-dimensional-frobenius}
\setcounter{theorem}{0}
\renewcommand{\thetheorem}{\thesection.\arabic{theorem}}
\renewcommand{\theHtheorem}{\thesection.\arabic{theorem}}

In this section, we prove Theorem~\ref{cor:diagonal-frobenius} on the diagonal Frobenius number.
Lemma~\ref{lem:kAMod} allows us to represent every lattice point in a suitable translate of $\operatorname{Cone}(B)$, where $B$ is a barycentric spanner of $A$. We extend this guarantee to a translate of $\operatorname{Cone}(A)$ by an additional shift, proving Theorem~\ref{cor:diagonal-frobenius}.

\begin{theorem}\label{thm:cone-shift-inclusion-revised}
Let $Z$ be a full-dimensional lattice. Let $A=\{\vec{a}_1,\dots,\vec{a}_n\} \subseteq Z$. Let $\vec{b}_1,\dots,\vec{b}_d$ be a barycentric spanner of $A$ and let $\Lambda$ be the lattice spanned by $\{\vec{b}_1,\dots,\vec{b}_d\}$. Suppose that $|A \bmod \Lambda'| \ge 2$ for every proper lattice $\Lambda' \subsetneq Z$. Then there exists a vector 
\[
\vec{s} = (2 \cdot 3^d\ \Bigl\lceil\frac{\det(\Lambda)}{|A|\det(Z)}\Bigr\rceil+d) \sum_{i=1}^d \vec{b}_i
\] 
such that
\[
\left(\vec{s} + \text{Cone}(A)\right) \cap Z \subseteq \widetilde{S}(A),
\]
where $\widetilde{S}(A) = \Bigl\{ \sum_{i=1}^n x_i \vec{a}_i : x_i \in \mathbb{Z}_{\ge 0} \Bigr\}$.
\end{theorem}

\begin{proof}
Let \(B=\{\vec{b}_1,\dots,\vec{b}_d\}\subseteq A\) be the vectors spanning
\(\Lambda\) given by Lemma~\ref{lem:kAMod}. 
Let $k= 2 \cdot 3^d\ \Bigl\lceil\frac{\det(\Lambda)}{|A|\det(Z)}\Bigr\rceil$. By Lemma~\ref{lem:HitResidues}, 
\[
    kA  \equiv Z \pmod \Lambda.
\]
By equation~(\ref{eq:Aindbox}), we have
\[
    kA\subseteq \left\{\sum_{i=1}^d x_i\vec{b}_i: |x_i|\le k \right\}.
\]
Let $\vec{s}_{1} = \sum_{i=1}^{d} k \vec{b}_i$. 
Define the parallelepiped
\[ 
    \mathcal{P} = \left\{\vec{s}_1-\sum_{i=1}^d \lambda_i \vec{b}_i:0\le \lambda_i< 1 \right\}.
\]
For each vector $\vec{v}\in kA$, there exists $(x_1,\dots,x_d)\in \mathbb{Z}_{\ge 0}^d$ such that
\(
    \vec{v}+\sum_{i=1}^{d}x_i\vec{b}_i\in \mathcal{P}.
\)
Since 
\[
    kA\equiv Z \equiv \mathcal{P}\cap Z\pmod \Lambda,
\]
each vector in $\mathcal{P}\cap Z$ can be written in the form $\vec{v}+\sum_{i=1}^{d} x_i \vec{b}_i$ for some $\vec{v}\in kA$ and $(x_1,\dots,x_d)\in \mathbb{Z}_{\ge 0}^d$.
It follows that
\[
    \mathcal{P}\cap Z \subseteq \widetilde{S}(A).
\]
Therefore we have 
\[
    \mathcal{P}\cap Z+\{\sum_{i=1}^d x_i\vec{b}_i:x_i\in \mathbb{Z}_{\ge 0}\} \subseteq \widetilde{S}(A).
\]
Since
\[
    \vec{s}_1+\operatorname{Cone}(B)
    \subseteq
    \mathcal{P}+
    \left\{\sum_{i=1}^d x_i\vec{b}_i:
    x_i\in\mathbb{Z}_{\ge0}\right\},
\]
we obtain
\[
    \bigl(\vec{s}_1+\operatorname{Cone}(B)\bigr)\cap Z
    \subseteq \widetilde{S}(A).
\]

Define
\[
\vec{s}_2=\vec{s}_1+d\sum_{i=1}^d\vec{b}_i,
\qquad \mathcal{C}=\vec{s}_1+\operatorname{Cone}(B).
\]
Let $\vec{v}\in(\vec{s}_2+\operatorname{Cone}(A))\cap Z$.
Write $\vec{v}=\vec{s}_2+\sum_{i=1}^n\lambda_i\vec{a}_i$ with $\lambda_i\ge0$, choosing a representation with the fewest nonzero coefficients.
The corresponding vectors must be linearly independent, so at most $d$ coefficients are nonzero.
By~\eqref{eq:Aindbox}, every $B$-coordinate of
$\sum_{i=1}^n(\lambda_i-\lfloor\lambda_i\rfloor)\vec{a}_i$
is at least $-d$. Therefore,
\[
\vec{v}-\sum_{i=1}^n\lfloor\lambda_i\rfloor\vec{a}_i
\in\mathcal{C}\cap Z\subseteq\widetilde S(A).
\]
Adding back the nonnegative integer combination gives $\vec{v}\in\widetilde S(A)$.
Thus $(\vec{s}_2+\operatorname{Cone}(A))\cap Z\subseteq\widetilde S(A)$,
where $\vec{s}_2=(k+d)\sum_{i=1}^d\vec{b}_i$.
\end{proof}

Replacing $\sum_{i=1}^d\vec b_i$ in the shift by $\sum_{i=1}^{|A|}\vec a_i$ adds a nonnegative integer combination of vectors in $A$, since $B\subseteq A$. Moreover, $\det(\Lambda)/\det(Z)\le\Delta_Z(A)$, so replacing this ratio by $\Delta_Z(A)$ can only increase the integer coefficient of the shift, again adding a nonnegative integer combination of vectors in $A$. As $\widetilde S(A)$ is closed under addition, every lattice point in the resulting translated cone still belongs to $\widetilde S(A)$, giving the following corollary.
\begin{corollary}\label{col:cone-shift-inclusion}
Let $Z$ be a full-dimensional lattice. Let $A=\{\vec{a}_1,\dots,\vec{a}_n\} \subseteq Z$. Suppose that $|A \bmod \Lambda'| \ge 2$ for every proper lattice $\Lambda' \subsetneq Z$. Then there exists a vector 
\[
\vec{s} = \left(2 \cdot 3^d\left\lceil\frac{\Delta_Z(A)}{|A|}\right\rceil+d\right) \sum_{i=1}^{|A|} \vec{a}_i
\] 
such that
\[
\left(\vec{s} + \text{Cone}(A)\right) \cap Z \subseteq \widetilde{S}(A),
\]
where $\widetilde{S}(A) = \Bigl\{ \sum_{i=1}^n x_i \vec{a}_i : x_i \in \mathbb{Z}_{\ge 0} \Bigr\}$.
\end{corollary}

Recalling the definition of $F_{\mathrm{diag}}(A)$ in the introduction, Corollary~\ref{col:cone-shift-inclusion} immediately implies Theorem~\ref{cor:diagonal-frobenius}.

\section{Proofs of Problem Reduction}\label{appdex:reduce-problem}
Here we prove the lemmas in Section~\ref{sec:problem-reduction}.
\lemreductiontomakespan*
\begin{proof}
It suffices to give an approximate feasibility test for a makespan threshold $T>0$. Indeed, a schedule has makespan at most $T$ if and only if its work satisfies $P_i\leq t_i:=s_iT$ for every machine $i$. We require the test to accept feasible capacities with high probability, and every \texttt{YES} answer to include a schedule with work at most $(1+\eps/4)\boldsymbol t$. Binary search on $T$ then yields the FPTAS, as stated at the end of the proof.

Empty job sets and the one-machine case are immediate. Otherwise, order the targets so that $t_1\geq\cdots\geq t_m>0$, and return \texttt{NO} if $\max J>t_1$ or $\Sigma(J)>\sum_i t_i$. 
Set $b=2\eps t_1/m$. Scan the jobs smaller than $b$, closing a group whenever its total reaches $b$. Each group has size in $[b,2b)$, and the residual set $R$ has $\Sigma(R)<b$. Set aside $R$, replace each group by one job, and retain the original jobs of size at least $b$, obtaining $J^\star$ in $O(n)$ time. Since $2b\leq t_1$, its sizes lie in $[b,t_1]$ and $|J^\star|\leq\Sigma(J)/b\leq m^2/(2\eps)$. If $J^\star$ is empty, assign all jobs to machine $1$.

Retain only the machines with targets at least $b$, say machines $1,\ldots,k$. Set $\bar t_1=t_1+2mb=(1+4\eps)t_1$ and $\bar t_i=t_i$ for $2\leq i\leq k$. We claim that if the original capacities are feasible, then $J^\star$ can be scheduled within $\bar{\boldsymbol t}$. Fix an original feasible schedule, remove $R$, and move the jobs on deleted machines to machine $1$. This adds at most $(m-k)b$ to its work. Every original job of size at least $b$ already lies on a retained machine. Keep these jobs in place. Place the grouped jobs to fill the total size of small jobs on each retained machine, and split the last grouped job. At most $k-1$ distinct groups are split. Assign each of them to machine $1$. The work on every other machine does not increase, and the first machine has work at most $t_1+(m-k)b+2(k-1)b\leq\bar t_1$. For the reverse direction, unpacking any schedule of $J^\star$ preserves its work coordinates, while restoring $R$ to machine $1$ adds less than $b$. This additional amount will be included in the final recovery bound.

Set $\Delta=\eps b$. For every job of size $p_j$ in $J^\star$, let $p'_j=\lfloor p_j/\Delta\rfloor$, and write $J'$ for the rounded multiset and $t'_i=\bar t_i/\Delta$. Then
\[
\frac1\eps\leq p'_j\leq\frac{m}{2\eps^2},\qquad \frac1\eps\leq t'_i\leq\frac{(1+4\eps)m}{2\eps^2},\qquad (1-\eps)p_j\leq\Delta p'_j\leq p_j.
\]
In particular, rounding down preserves feasibility for the scaled targets, and restoring the sizes increases work by at most a factor $1/(1-\eps)$.

Partition $J'$ into classes $J_\alpha=J'\cap[\alpha/\eps,2\alpha/\eps)$ for $\alpha=1,2,4,\ldots$; there are at most $O(\log(m/\eps))$ classes. For each class, retain the machines with $t'_i\geq\alpha/\eps$. No other machine can receive a job of this class in a feasible schedule. Divide the retained targets by $\alpha$ and set $p''_j=\lfloor p'_j/\alpha\rfloor$. The resulting instance is admissible: its sizes are integers in $[1/\eps,2/\eps)$, its job count is $O(1/\eps)$, and its targets are positive and $O(1/\eps^2)$. Also, $(1-\eps)p'_j\leq\alpha p''_j\leq p'_j$, giving the same restoration factor as before. Write $J''$ for the twice-rounded multiset with sizes $\alpha p''_j$ in these common units. Every feasible schedule for $J'$ remains feasible for $J''$.  Apply the assumed algorithm, divide the failure budget among these calls, and restore the scale of each returned set.

Suppose all class calls succeed. Project the returned sets onto coordinates $2,\ldots,k$ and round them down on grids with spacings $\eps t'_i$. Combine them by Lemma~\ref{lem:fft}. Then restore the first coordinate as $\wt P_1=\max\{0,\Sigma(J'')-\sum_{i=2}^k\wt P_i\}$. The accumulated class and grid errors are $\widetilde O(\eps t'_i)$. Let $\eta=\widetilde O(\eps)\leq1$ be a known common relative bound, enlarged to cover the sum of these errors in coordinate $1$, since $t'_i\leq t'_1$ and $k$ is fixed. In each intermediate sum and the final set, discard points with a coordinate exceeding $(1+\eta)t'_i$. The class profiles of a feasible schedule and their partial sums lie below $\boldsymbol t'$, so their representatives survive. Conversely, every retained sum approximates a feasible schedule. Each grid has $\widetilde O((1/\eps)^{k-1})$ points, giving total construction time $\widetilde O(n+(1/\eps)^{m-1})$.
If the original capacities are feasible, a vector survives; conversely, every surviving vector corresponds to a schedule for $J''$ with work at most $(1+2\eta)t'_i=(1+\widetilde O(\eps))t'_i$.

Adjust $\eps$ by dividing by a sufficiently large polylogarithmic factor, so that the preceding bound is at most $1+\eps/4$. This also absorbs the failure-budget split below and changes the running time only by polylogarithmic factors. Return \texttt{NO} if no vector survives. Otherwise, recover one representative and return \texttt{YES} together with a schedule whose work is at most $(1+\eps/4)\boldsymbol t$. Hence feasible capacities are accepted on successful calls, and every accepted schedule satisfies the required bound.

Finally, standard binary search on $T$ between $\Sigma(J)/\sum_i s_i$ and $\Sigma(J)/\max_i s_i$, with relative search accuracy $\eps/4$, uses $O(\log(m/\eps))$ instances. When all calls succeed, it yields a schedule with makespan at most $(1+\eps/4)^2\operatorname{OPT}\leq(1+\eps)\operatorname{OPT}$. Split the total failure budget $q$ among these instances. A union bound gives success probability at least $1-q$, and the logarithmic number of instances preserves the claimed running time.
\end{proof}
\lemreducetopartialprofileproblem*
\begin{proof}
For one machine, there is only one possible work profile, which we can test directly. Assume $m\geq2$ and put $c=(2m-1)/(2m-2)$. In each coordinate, cover $[0,t_i]$ by its intersections with $[0,1/\eps)$ and the intervals $[\kappa_i/\eps,c\kappa_i/\eps)$, where $\kappa_i=1,c,c^2,\ldots$ and $\kappa_i/\eps\leq t_i$. Enumerate the products of these intervals. Since $m$ is fixed and $t_i=O(1/\eps^2)$, their number is polylogarithmic in $1/\eps$.

Consider one such box. A profile coordinate below $1/\eps$ must be zero, because every job has size at least $1/\eps$. Remove the coordinates with interval $[0,1/\eps)$ temporarily, remembering their positions. If none remain, the box contributes a profile only when $J$ is empty. If one remains, assigning all jobs to that machine is the only possibility, which we test directly.

Suppose that $d+1\geq2$ coordinates remain. Relabel them within this box so that $\kappa_1\leq\cdots\leq\kappa_{d+1}$. Discard the box if its lower endpoints sum to more than $\Sigma(J)$. Otherwise, omitting the last coordinate leaves parameters $\boldsymbol\kappa=(\kappa_1,\ldots,\kappa_d)$ satisfying
\[
 \Sigma(J)\geq\sum_{i=1}^{d+1}\frac{\kappa_i}{\eps} \geq\frac{d+1}{d}\sum_{i=1}^d\frac{\kappa_i}{\eps}.
\]
They lie between one and $O(1/\eps)$, and $c\leq(2d+1)/(2d)$. Thus the projected box is contained in the target box of an admissible partial-profile instance.

Let $\boldsymbol\delta=\widetilde O(\boldsymbol\kappa)$ be the routine's error bound. For each reported partial vector, restore the omitted coordinate by setting
\[
 \widetilde{\boldsymbol s}= \left(\widetilde s_1,\ldots,\widetilde s_d, \Sigma(J)-\sum_{i=1}^d\widetilde s_i +\sum_{i=1}^d\delta_i\right),
\]
and then restore the removed zero coordinates and the original machine order. On a successful call, the nearby partial schedule assigns total work at most $\Sigma(J)$, so the restored coordinate is nonnegative. Its error in that coordinate is at most $2\sum_i\delta_i$.

Every complete profile in the target box belongs to an enumerated box, and its projection has a representative in the corresponding partial-profile call. For a retained coordinate, $\kappa_i\leq\eps t_i$, so its error is $\widetilde O(\eps t_i)$. The omitted coordinate has the largest $\kappa_i$ in its box. Its error is consequently $2\sum_{i=1}^d\delta_i=\widetilde O(\kappa_{d+1}) =\widetilde O(\eps t_{d+1})$ as well. This proves that every required complete profile is covered.

Taking the union over all boxes gives the same approximation guarantees. Each call has dimension at most $m-1$, and there are only polylogarithmically many enumerated partial-profile boxes, giving the claimed output size and running time. Split the total failure budget $q$ among these boxes. A union bound gives success probability at least $1-q$, and the logarithmic number of instances preserves the claimed running time.
\end{proof}

\section{Extensions to Other Load Objectives}\label{sec:other-objects}
We now consider more general objectives determined by the machine loads. Given a fixed function $F:\mathbb R_{\geq 0}^m\to\mathbb R_{\geq 0}$ and a choice of minimization or maximization, the goal is to find a feasible schedule $\sigma$ that minimizes or maximizes $F(L_1(\sigma),\ldots,L_m(\sigma))$. The machine speeds and the objective function determine how each work profile is evaluated, whereas the set $\mathcal P(J)$ of feasible work profiles depends only on the jobs.

Recall that $F$ is well-behaved if it can be evaluated to relative accuracy $\eps$ in $\widetilde O(1)$ time and, for all $\boldsymbol x,\boldsymbol y\in\R_{\geq0}^m$ and $\eps\in(0,1)$, 
\[
(1-\eps)\boldsymbol x\leq\boldsymbol y\leq(1+\eps)\boldsymbol x
\quad\Longrightarrow\quad
(1-O(\eps))F(\boldsymbol x)\leq F(\boldsymbol y)\leq(1+O(\eps))F(\boldsymbol x),
\]
where the constants hidden in $O(\eps)$ depend only on $F$ and $m$.
This condition is closely related to the relative continuity condition (Condition $(F^*)$) in~\cite{AAW+98,ES04}.

Recall that $\mathcal P(J)$ is the set of all feasible work profiles and $\mathcal P(J,[\boldsymbol0,\boldsymbol t])=\mathcal P(J)\cap[\boldsymbol0,\boldsymbol t]$. We first reduce minimization and maximization to an additive profile algorithm that approximates $\mathcal P(J,[\boldsymbol 0,\boldsymbol t])$ with additive error $\widetilde O(\eps\boldsymbol t)$ in $\widetilde O(n+(1/\eps)^{m-1})$ time. We then construct this profile algorithm from the normalized complete-profile algorithm in Lemma~\ref{lem:reduction-to-normalized}.

The first reduction is not immediate, since the additive approximation provides a good relative guarantee only for work profiles on the scale of $\boldsymbol t$.
The key is to find a target vector $\boldsymbol t$ such that $P_i\leq t_i<2P_i$ for every positive coordinate of the optimal profile $\boldsymbol P$. Such a target lets us convert the additive profile error into relative error and then control the objective value by stability. We obtain a small collection of targets by preprocessing the jobs, using different arguments for minimization and maximization.

For minimization, we delete jobs that are small compared with a largest job. This bounds the ratio between the largest and smallest remaining job sizes, so a geometric grid gives only polylogarithmically many target vectors for fixed $m$. After finding a schedule for the remaining jobs, we restore all deleted jobs to the machine containing a largest job, causing only a small relative increase in its work. This extends the small-job deletion argument used for power objectives in~\cite{EL14a}.

\begin{lemma}\label{lem:profile-to-min-objectives}
Suppose a profile algorithm computes, with probability at least $1-q$, a set $\widetilde S$ of size $\widetilde O((1/\eps)^{m-1})$ approximating $\mathcal P(J,[\boldsymbol0,\boldsymbol t])$ with additive error $\widetilde{O}(\eps\boldsymbol t)$ in $\widetilde O(|J|+(1/\eps)^{m-1})$ time. Then related-machine scheduling with any coordinatewise nondecreasing well-behaved objective $F$ admits a randomized FPTAS for minimization in $\widetilde O(n+(1/\eps)^{m-1})$ time.
\end{lemma}

\begin{proof}
The empty job set and the case of a single machine are immediate. Choose $\rho\leq1/8$ as a sufficiently small constant multiple of $\eps$ and delete all jobs smaller than $\rho\max J/n$. Their total size is less than $\rho\max J$. Removing them from an optimal schedule cannot increase the objective. It therefore suffices to find a schedule for the remaining jobs with approximation factor $1+\eps/4$. We then put all deleted jobs on the machine containing a largest job. Only this machine's work increases, by at most a $\rho$ fraction, so stability bounds the restoration cost by $1+O(\rho)$. The resulting factor $(1+\eps/4)(1+O(\rho))$ is at most $1+\eps$ when $\rho$ is small enough. Below, $J$ denotes the retained jobs, while $n$ remains the original number of jobs.

Enumerate all nonempty subsets of machines as possible sets of occupied machines. For each subset, set $t_i=0$ outside it and choose each positive target from $\{\min J,2\min J,4\min J,\ldots\}$, stopping at the first value at least $\Sigma(J)$. The number of target vectors is $O((1+\log(\Sigma(J)/\min J))^m)$, which is $\widetilde O(1)$ since $\min J\geq\rho\max J/n$.

Divide the failure budget $q$ among these calls. In each call, divide the accuracy parameter $\rho$ by a sufficiently large polylogarithmic factor, so that the additive error is at most $\rho\boldsymbol t$. This changes the running time and output size only by polylogarithmic factors. Retain only vectors $\widetilde{\boldsymbol P}\in\widetilde S$ satisfying $\widetilde P_i\geq t_i/2-\rho t_i$ whenever $t_i>0$, and $\widetilde P_i=0$ whenever $t_i=0$.

Suppose all calls succeed. By the reverse approximation guarantee, every retained vector has an associated feasible profile $\boldsymbol P$ with $|P_i-\widetilde P_i|\leq\rho t_i$. If $t_i>0$, then $P_i\geq t_i/2-2\rho t_i\geq t_i/4$, so $|P_i-\widetilde P_i|\leq4\rho P_i$. If $t_i=0$, then $P_i=\widetilde P_i=0$. Dividing by the positive machine speeds preserves these relative bounds. Thus, stability bounds the relative difference between $F(\widetilde{\boldsymbol P}/\boldsymbol s)$ and the objective value of its associated schedule by $O(\rho)$.

For an optimal profile $\boldsymbol P$ of the retained jobs, one guessed target satisfies $P_i\leq t_i<2P_i$ on every occupied machine and $t_i=0$ elsewhere. Its representative satisfies $\widetilde P_i\geq P_i-\rho t_i\geq t_i/2-\rho t_i$, so it survives the filter. Evaluate $F(\widetilde{\boldsymbol P}/\boldsymbol s)$ to relative accuracy $\rho$ for every retained vector and choose a vector with the smallest estimate. Recover its associated schedule. 
Each call returns $\widetilde O((1/\eps)^{m-1})$ vectors, and each evaluation takes $\widetilde O(1)$ time. Together with preprocessing and recovery, the total running time is $\widetilde O(n+(1/\eps)^{m-1})$. A union bound gives success probability at least $1-q$.
\end{proof}

For maximization, we need to control the loss on every machine when small jobs are deleted. We select up to $m$ jobs whose sizes are well separated; spreading them across the machines ensures that deletion causes only a small relative loss in the work on each machine. Then we use the selected jobs to define at most $m$ intervals. These intervals give a polylogarithmic list of target values for each machine.

\begin{lemma}\label{lem:profile-to-max-objectives}
Suppose a profile algorithm computes, with probability at least $1-q$, a set $\widetilde S$ of size $\widetilde O((1/\eps)^{m-1})$ approximating $\mathcal P(J,[\boldsymbol0,\boldsymbol t])$ with additive error $\widetilde{O}(\eps\boldsymbol t)$ in $\widetilde O(|J|+(1/\eps)^{m-1})$ time. Then related-machine scheduling with any coordinatewise nondecreasing well-behaved objective $F$ admits a randomized FPTAS for maximization in $\widetilde O(n+(1/\eps)^{m-1})$ time.
\end{lemma}

\begin{proof}
The empty job set and the case of a single machine are immediate. Choose $\rho\leq1/8$ as a sufficiently small constant multiple of $\eps$. We first restrict the job sizes to at most $m$ intervals, each with endpoint ratio at most $n/\rho$.

Select a largest job and denote its size by $p_1$. After selecting $p_j$, select the largest job strictly smaller than $\rho p_j/n$, if one exists. Stop when no such job exists or when $m$ jobs have been selected, and write $p_1,\ldots,p_k$ for their sizes. If $k<m$, retain every job. If $k=m$, delete all jobs smaller than $\rho p_m/n$. Their total size is less than $\rho p_m$, and every retained job belongs to one of the intervals $[\rho p_j/n,p_j]$. Below the last interval, there are either no jobs or only deleted jobs. Each selection uses one scan of $J$, so this step takes $O(mn)=O(n)$ time.

We next show why deletion is safe. If $k<m$, nothing was deleted. Otherwise, consider an optimal schedule. Whenever a machine has no selected job, another machine has at least two. Move a smaller selected job from the latter to the former, leaving a larger selected job on the source machine. By the choice of the selected jobs, the moved job's size is less than $\rho/n$ times the larger job's size. Thus, the source machine loses less than a $\rho/n$ fraction of its current work, while the receiving machine's work increases. Each move increases the number of machines containing a selected job. After at most $m-1$ moves, every machine has one, and the work on every machine remains at least $(1-\rho/n)^{m-1}\geq1-\rho$ times its original value, since $k=m$ implies $m\leq n$.
When $k=m$, every machine now has work at least $p_m$. Deleting jobs of total size less than $\rho p_m$ therefore removes at most a $\rho$ fraction of the current work on any machine. If $\boldsymbol P$ is the optimal profile, the remaining work is consequently at least $(1-\rho)^2\boldsymbol P\geq(1-2\rho)\boldsymbol P$. In either case, since the objective function $F$ is nondecreasing and well-behaved, the optimum for the retained jobs is at least $1-O(\rho)$ times the original optimum.

Now consider any schedule of the retained jobs, which we again denote by $J$, keeping $n$ as the original number of jobs. On each occupied machine, the work lies between the size of its largest assigned job and $n$ times that size, so it belongs to one of the intervals $[\rho p_j/n,np_j]$. For each interval, use the targets $\{\rho p_j/n,2\rho p_j/n,4\rho p_j/n,\ldots\}$, stopping at the first value at least $np_j$. Include $0$ in the list to cover unoccupied machines. There are at most $m$ intervals, each contributing $O(1+\log(n/\rho))$ targets. Thus, the list has $O(m(1+\log(n/\rho)))$ values. Choosing a value independently for each coordinate gives $O((m(1+\log(n/\rho)))^m)=\widetilde O(1)$ target vectors.

Divide the failure budget $q$ among these calls. As in Lemma~\ref{lem:profile-to-min-objectives}, divide the accuracy parameter $\rho$ by a sufficiently large polylogarithmic factor, including the dependence on the per-call failure budget, so that each call has additive error at most $\rho\boldsymbol t$. Retain only vectors $\widetilde{\boldsymbol P}\in\widetilde S$ satisfying $\widetilde P_i\geq t_i/2-\rho t_i$ when $t_i>0$ and $\widetilde P_i=0$ when $t_i=0$. Evaluate $F(\widetilde{\boldsymbol P}/\boldsymbol s)$ to relative accuracy $\rho$ for every retained vector and recover the schedule associated with a vector having the largest estimate.

Suppose all calls succeed. The same argument as in Lemma~\ref{lem:profile-to-min-objectives} shows that the representative of an optimal profile of the retained jobs survives, and every retained vector differs from its associated feasible profile by at most a $4\rho$ fraction in each positive coordinate, with zero coordinates preserved exactly. Stability and the approximate evaluations therefore give a recovered schedule with objective value at least $1-O(\rho)$ times the optimum for the retained jobs. Assign all deleted jobs to any machines; this cannot decrease the objective. Combining this bound with the deletion loss gives a factor $1-O(\rho)\geq1-\eps$ for sufficiently small $\rho$.

Each call returns $\widetilde O((1/\eps)^{m-1})$ vectors, and each evaluation takes $\widetilde O(1)$ time. There are only $\widetilde O(1)$ calls, so the total running time, including preprocessing and recovery, is $\widetilde O(n+(1/\eps)^{m-1})$. A union bound gives success probability at least $1-q$.
\end{proof}

We now show that approximating the whole set $\mathcal P(J,[\boldsymbol0,\boldsymbol t])$ reduces to the complete-profile problem.
This lets us extend our algorithm to any fixed coordinatewise nondecreasing well-behaved load objective.

\begin{lemma}\label{lem:reduction-to-normalized}
There is a profile algorithm that computes, with probability at least $1-q$, a set $\widetilde S$ of size $\widetilde O((1/\eps)^{m-1})$ approximating $\mathcal P(J,[\boldsymbol0,\boldsymbol t])$ with additive error $\widetilde O(\eps\boldsymbol t)$ in $\widetilde O(|J|+(1/\eps)^{m-1})$ time if any complete-profile problem $(J,\boldsymbol t,q)$ can be approximately solved in $\widetilde O(|J|+(1/\eps)^{m-1})$ time.
\end{lemma}

\begin{proof}
Handle empty job sets and instances with at most one positive target directly. Otherwise, remove zero-target machines and order the remaining targets so that $t_1\geq\cdots\geq t_m>0$. Return the empty set if $\max J>t_1$ or $\Sigma(J)>\sum_i t_i$. We may therefore assume that $\Sigma(J)\leq m t_1$.

Let $R$ contain the jobs outside all intervals $[\eps t_i/n,t_i]$. In any profile in the target box, a job of $R$ assigned to machine $i$ is smaller than $\eps t_i/n$, so deleting $R$ changes coordinate $i$ by less than $\eps t_i$. Also, $\Sigma(R)<\eps t_1$, because every job is at most $t_1$. Thus any schedule of the retained jobs extends to an original schedule by placing $R$ on machine $1$, with error less than $\eps t_1$. If no jobs remain, return the singleton set containing the zero vector.

For each retained size $p_j\in[\alpha/\eps,2\alpha/\eps)$, where $\alpha$ is a power of two, round down to $\alpha\lfloor p_j/\alpha\rfloor$. This decreases each size by at most an $\eps$ fraction. Whenever a rounded size occurs more than $m$ times, replace two copies by one job of twice that size, and repeat until no such size remains. Equal-sized jobs are interchangeable because every job may be assigned to any machine. Conversely, splitting a merged job preserves the work on every machine. Hence each merge preserves the entire profile set of the rounded jobs.

Let $J'$ be the resulting multiset. Each size now occurs at most $m$ times. Doubling preserves the integer factor in $[1/\eps,2/\eps)$, so each class $J_\alpha=J'\cap[\alpha/\eps,2\alpha/\eps)$ contains at most $m/\eps$ jobs. A resulting job contains at most $n$ original jobs; if $p$ is their largest original size, its size lies between $(1-\eps)p$ and $np$. Since $p$ belongs to some $[\eps t_i/n,t_i]$, all resulting sizes lie in the union of the intervals $[(1-\eps)\eps t_i/n,nt_i]$. These intervals meet only $O(m(1+\log(n/\eps)))$ classes. Each merge reduces the job count, so sorting and merging with an ordered dictionary take $\widetilde O(n)$ time without visiting empty size intervals.

For each nonempty class, divide its sizes by $\alpha$ and use targets $\min\{t_i,\Sigma(J_\alpha)\}/\alpha$ on all $m$ machines. Capping a target by the class total excludes no class profile. The normalized instance has $O(1/\eps)$ integer jobs in $[1/\eps,2/\eps)$ and positive targets at most $2m/\eps^2$, so it is admissible. Apply the assumed algorithm, divide the failure budget among these calls, and restore the scale of each returned set.

Suppose all calls succeed. Project the returned sets onto coordinates $2,\ldots,m$ and round them down on grids with spacings $\eps t_i$. Combine them by Lemma~\ref{lem:fft}. For each class and each partial sum, retain only points whose coordinate $i$ is at most $t_i$ plus the accumulated error. Every required class profile and its partial sums satisfy these upper bounds, so their representatives survive. Conversely, every reported sum is close to a sum of feasible class profiles; the classes are disjoint, so this is a feasible profile for $J'$. The total error is $\widetilde O(\eps t_i)$ in each stored coordinate. Each grid contains $\widetilde O((1/\eps)^{m-1})$ points.

For each final vector, restore its first coordinate as $\max\{0,\Sigma(J')-\sum_{i=2}^m\wt P_i\}$. The fixed total work makes its error at most the sum of the errors in the stored coordinates; truncating to zero cannot increase its distance from a nonnegative true coordinate. Since $t_i\leq t_1$, this error is $\widetilde O(\eps t_1)$. Deletion and rounding change any original profile in the target box by at most $2\eps t_i$ in coordinate $i$, and pairing preserves the rounded profile. This proves the forward approximation.

For the reverse approximation, take a feasible profile of $J'$ close to a reported vector and unpack the merged jobs. For $i\geq2$, the truncation bounds its work by $t_i+\widetilde O(\eps t_i)$; its first coordinate is at most $\Sigma(J')\leq m t_1$. Restoring the original sizes increases each work coordinate by at most a factor $1/(1-\eps)$, hence by $\widetilde O(\eps t_i)$. Finally, restore $R$ on machine $1$, adding less than $\eps t_1$. This gives an original feasible profile within the required error, as allowed outside the target box.

Restore the removed zero coordinates and the original machine order. Since each final grid point determines one first coordinate, the returned set $\widetilde S$ has size $\widetilde O((1/\eps)^{m-1})$. There are only polylogarithmically many class calls and merges, each taking $\widetilde O((1/\eps)^{m-1})$ time, in addition to preprocessing. The total time is $\widetilde O(n+(1/\eps)^{m-1})$, and a union bound gives success probability at least $1-q$.

Lemma~\ref{lem:reduction-to-normalized}, together with Lemma~\ref{lem:complete-profile-algorithm}, supplies the profile algorithm assumed in Lemmas~\ref{lem:profile-to-min-objectives} and~\ref{lem:profile-to-max-objectives}. These lemmas prove Theorem~\ref{thm:main-other-object}, with the stated success probability obtained by choosing an inverse-polynomial failure parameter.
\end{proof}

\bibliographystyle{alphaurl}
\bibliography{ref}

\end{document}